\documentclass[fleqn,usenatbib]{mnras}

\usepackage{newtxtext,newtxmath}

\usepackage[T1]{fontenc}
\usepackage{gensymb}
\usepackage{graphicx}
\usepackage{epstopdf}
\usepackage{dcolumn}
\usepackage{bm}
\usepackage{hyperref}
\usepackage{titlesec}
\usepackage{listings}
\usepackage{natbib}
\usepackage{cprotect}
\usepackage{booktabs}
\usepackage{orcidlink}
\DeclareRobustCommand{\VAN}[3]{#2}
\let\VANthebibliography\thebibliography
\def\thebibliography{\DeclareRobustCommand{\VAN}[3]{##3}\VANthebibliography}
\newcommand{\overbar}[1]{\mkern 1.5mu\overline{\mkern-1.5mu#1\mkern-1.5mu}\mkern 1.5mu}
\newcommand{\ee}[1]{\mbox{$10^{#1}$}}
\newcommand{\tee}[1]{\mbox{$\times 10^{#1}$}}
\newcommand{\persec}{\mbox{$\,{\rm s^{-1}}$}}

\newcommand{\percmsq}{\mbox{$\,{\rm cm^{-2}}$}}
\newcommand{\cgsflux}{\mbox{$\,{\rm erg\,\percmsq\,\persec}$}}

\usepackage{graphicx}	
\usepackage{amsmath}	

\title[NGC 300 ULX-1, NICER Than Ever Before]{NGC 300 ULX-1, NICER Than Ever Before: A Reanalysis of an Ultraluminous X-ray Pulsar with NICER, its SCORPEON Background Model, and Swift}

\author[O. H. Wilson and S. Guillot]{
Oliver H. Wilson \orcidlink{0009-0004-5960-1975},$^{1}$\thanks{oliver.h.wilson@mail.mcgill.ca}
Sebastien Guillot \orcidlink{0000-0002-6449-106X}$^{2}$
\\
$^{1}$Department of Physics and Astronomy,
Haverford College,
370 Lancaster Avenue,
Haverford, Pennsylvania 19041, USA\\
$^{2}$Universit\'{e} de Toulouse, CNES, CNRS, IRAP, Toulouse, France.\\
}

\date{Accepted XXX. Received YYY; in original form ZZZ}

\pubyear{\the\year{}}

\begin{document}
\label{firstpage}
\pagerange{\pageref{firstpage}--\pageref{lastpage}}
\maketitle
 
\begin{abstract}
We present a reanalysis of 97 observations taken with NICER in 2018 of the ultraluminous X-ray pulsar NGC 300 ULX-1. We use the \texttt{SCORPEON} model for the NICER background spectrum, and also model the contribution of the nearby contaminant source NGC 300 X-1. We also supplement the NICER analysis with a reanalysis of 49 contemporaneous Swift XRT observations. We search for spectral evolution following three spin frequency glitches that were detected in 2018, and perform a statistical analysis of the likelihood of any spectral counterpart to the glitches, finding no evidence of a consistent effect on the observed spectrum. We perform a Lomb-Scargle periodogram analysis and find weak and tentative evidence for a secondary periodicity in the spectral parameters of approximately 60 days, which we argue could be caused by free precession of a neutron star with a magnetic field of order \(10^{15}\ \mathrm{G}\). Finally, building on previous work, we investigate the rapid decline in the source's flux, finding spectral evolution consisting of increases in photon index as well as column density and apparent disk radius for the relevant models. We argue that this evolution qualitatively agrees with obscuration due to precession of a warped disk as the primary mechanism behind the dimming of the source, but our results also suggest a more complex picture than can be explained with simple single-mechanism models of the system's evolution. Finally, we discuss the significance of these results in the context of the overall literature about both NGC~300~ULX-1~and ultraluminous X-ray pulsars in general.
\end{abstract}




\section{\label{sec:level1}Introduction}
Ultraluminous X-ray Pulsars (ULXPs) are super-Eddington X-ray sources that exhibit phase-coherent pulsations, and are powered by accreting neutron stars. The existence of ULXPs was confirmed by \cite{Bachetti2014} after the observation of X-ray pulsations from M82 X-2. Since then, the field has seen the discovery of a small population of about 10 ULXPs, as well as extensive observational and theoretical work probing the characteristics of this class of source, including the mechanism by which these sources accrete above the Eddington limit (the theoretical maximum luminosity for an accreting compact object), which is still not fully understood \citep{2023NewAR..9601672K}. These sources are scientifically interesting as stellar laboratories for high-energy and relativistic physics due to their extreme properties (namely the amount of energy released by the accretion process as well as the extreme magnetic fields and densities of the central compact objects). Studying ULXPs in particular can provide additional insight into the properties of neutron stars, and these sources also have unique physical dynamics compared to other ULXs due to the more complex magnetic field geometries that are possible around neutron stars and the existence of a physical neutron star surface that the accretion is impacting.
\\\\
NGC 300 ULX-1 (ULX-1) was first detected as a suddenly visible optical source in the galaxy NGC 300 by \cite{2010CBET.2289....1M}. It was initially classified as a supernova and given the name SN2010da. Follow-up observations by Chandra finally confirmed it to be an accreting compact object, classifying it as a black hole \citep{2011ApJ...739L..51B}, though they found that the luminosity had declined by a factor of \(\sim25\). In late 2015, it was observed again increasing in luminosity from \(4\times10^{36}\ \mathrm{erg/s}\) to \(4\times10^{37}\ \mathrm{erg/s}\) in a 6-month period \citep{2016MNRAS.457.1636B}. Finally, \cite{2018MNRAS.476L..45C} found both strong pulsations and an increase in luminosity to \(5\times10^{39}\ \mathrm{erg/s}\), making it both an X-ray pulsar and an ultraluminous source, causing the authors to rename it to NGC 300 ULX-1. In addition, they found a spin-up rate (\(\dot P\)) of \(-5.56\times 10^{-7}\ \mathrm{s/s}\), the largest of any known X-ray pulsar at the time. These discoveries prompted an extended series of observations of the source by the Neutron Star Interior Composition Explorer (NICER) over the course of 2018.
\\\\
This investigation of NGC 300~ULX-1 was subsequently published in \cite{2019ApJ...879..130R}. An extensive timing analysis of the 97 observations was performed, making use of NICER's excellent timing sensitivity and the high cadence of observations (\(\sim1\ \rm{day}^{-1}\)). In addition to documenting a consistent and roughly linear increase in the pulsar spin frequency, they found evidence for 2--3 spin-down glitches (sudden decreases in spin frequency) over the course of their observations. The amplitudes of these glitches relative to ULX-1's spin frequency were larger than any known glitch in radio pulsars \citep{2011MNRAS.414.1679E}. In their analysis of the spectral evolution of the source, they found no evidence of spectral evolution coincident with the glitches, but with fairly large uncertainties on the best fit parameters of their spectral model. They did, however, observe a significant decline in the source's flux over the course of their observations, from about 50 times the Eddington luminosity to just below it.
\\\\
A subsequent analysis in \cite{2019MNRAS.488.5225V} explored possible mechanisms for this decline in flux using the spectral and flux data from the NICER observations as well as observations from a simultaneous observing campaign made by the Neil Gehrels Swift Observatory's (hereafter Swift) X-ray Telescope (XRT). They found that the accretion-driven spin-up of the central pulsar remained constant even as the flux declined, and therefore suggested that this decline was not due to a decrease in the accretion rate, but instead due to optical thickening in some part of the system. They proposed 2 possible mechanisms for such an optical thickening: outflows or precession in the accretion disk. 
\\\\
A limitation of the analysis of the NICER data in \cite{2019ApJ...879..130R} arises from their choice to not attempt to account for the effect of a contaminating source in the NICER data. This contaminant is an accreting black hole named NGC 300 X-1 (X-1), located in the same galaxy as NGC 300 ULX-1 at an angular separation of 1' 7.21" (compared to the 30 arcmin\(^2\) field of view of NICER), and well within the NICER field of view during all of the observations from 2018. In contrast to ULX-1, the flux from X-1 remained constant during 2018 at about an order of magnitude lower than the peak flux of ULX-1 \citep{2021ApJ...910...74B}. This means that the effects of this contamination are not catastrophic early in the NICER observations, and it does not disprove the analysis of Ray et al., which focused on these early observations, but limited their accuracy and prevented them from accurately describing the spectral behavior of NGC 300 ULX-1 late in its evolution. A subsequent analysis of the same data that included a model of the contaminant was carried out by \cite{2022ApJ...940..138N}. However, their use of the \texttt{3C50} background model rather than \texttt{SCORPEON} created other limitations on their analysis, as discussed in Appendix \ref{3C50 limitations}.
\\\\
Meanwhile, the spectral analysis in \cite{2019MNRAS.488.5225V} was performed primarily using Swift data, meaning they were able to separate the contaminant because of Swift's ability to take images. However, they were limited by Swift's lower sensitivity compared to NICER, resulting in large errors on their measurements of the spectral parameters for each observation, especially late in the campaign after the source's flux had dropped by a factor of 20 or more. Their constraints on the hardness ratio in particular become much weaker around MJD 58370. Therefore, there are potential improvements to be made on all three analyses \citep{2019ApJ...879..130R, 2019MNRAS.488.5225V, 2022ApJ...940..138N} by reanalyzing the NICER data with \texttt{SCORPEON} and a model of the contaminant NGC 300 X-1.
\\\\
This work substantially improves on prior studies of NGC 300 ULX-1 by using both the \texttt{SCORPEON} background model and a model of the contaminant in order to maximally isolate the contribution from the source, something which has not yet been done by any previous work. This improved isolation increases the accuracy and precision of the fits of the spectral source model. Using these methods of accounting for the background and contaminant, we fit absorbed powerlaw and absorbed powerlaw+disk blackbody models to the NICER data. In addition, we process Swift X-ray Telescope observations taken during the same period in 2018, and fit an absorbed powerlaw to these data. We describe these methods in Section \ref{methods}, and show the results of the fits in Section \ref{results}. We analyze the implications of these results in Section \ref{analysis}. First, we statistically evaluate whether the glitches detected by \cite{2019ApJ...879..130R} can be associated with any changes in the spectra. We also discuss unusual spectral evolution near the time of the third glitch specifically. We use Lomb-Scargle periodograms to search for secondary periodicities in the data, and discuss possible causes of these. Finally, we evaluate the evidence about the cause of the source's decline in flux. In Section \ref{discussion}, we also discuss recent multi-wavelength studies of ULX-1 and their relationship to our results, and provide an argument for continued monitoring of the source.
\section{Methods\label{methods}}
\subsection{NICER Data and Spectral Analysis\label{NICERmethods}}
\subsubsection{NICER Observations and Data Reduction}
We analyze the same data from the 2018 NICER observing campaign as used by \cite{2019ApJ...879..130R}, retrieved through the High Energy Astrophysics Science Archive Research Center (HEASARC) digital archive\footnote{Available here: \href{https://heasarc.gsfc.nasa.gov/xamin/}{https://heasarc.gsfc.nasa.gov/xamin/}}, with OBSIDs 1034200101-97. These observations were taken from 6 February to 20 October 2018, though only one observation was made in February before the source passed too close to the Sun for observation, so the remaining 96 observations were made from May 1 to October 20 2018, a period of 172 days. Raw exposure times ranged from 47 s to 15 ks, with the vast majority of observations having exposures of around 1--5 ks. We excluded OBSID 1034200170 from the analysis because it had too short of an exposure and too few photon counts to be analyzed with the same statistical methods as the rest of the NICER data.
\\\\
The first level of reduction of the raw data was performed using the \verb|nicerl2| function from the HEAsoft package\footnote{See \href{https://heasarc.gsfc.nasa.gov/docs/software/lheasoft/}{https://heasarc.gsfc.nasa.gov/docs/software/lheasoft/}} (version 6.35, CALDB version 2024-02-06, NICERDAS version 11a), with the default options selected (for example, a maximum undershoot photon count rate of 500 ct/s, and a maximum overshoot rate of 30 ct/s).
We then carried out further screening using \verb|psrpipe| from the NICERsoft suite (available on GitHub\footnote{\href{https://github.com/paulray/NICERsoft}{https://github.com/paulray/NICERsoft}}), specifically for removal of undershoots and overshoots. We manually set undershoot and overshoot limits for each observation to remove any parts of the data with spikes in the over/undershoot rates that corresponded to spikes in the overall count rate. Because of the source proximity to the Sun (initially an angle of \(\sim60 \degree\)) near the beginning of the observations, undershoot rates started quite high, at 200 ct/s or above, due to optical loading, but declined over the course of the observations. These higher-undershoot observations were not removed, except the sections of them with true spikes in the count rates. This choice is consistent with the current best practice recommendations\footnote{Available here: \href{https://heasarc.gsfc.nasa.gov/docs/nicer/analysis_threads/light-leak-analysis/}{$\mathrm{https://heasarc.gsfc.nasa.gov/docs/nicer/analysis\_threads/}$ $\mathrm{light\text-leak\text-analysis/}$}} from the NICER team, who state that a maximum of 500 ct/s undershoot rates are acceptable. Overshoots, caused by the interaction of very energetic charged particles (mostly cosmic rays and solar wind) with the detector, remained at non-problematic levels for the observations and data was only removed when the overshoot rate exceeded 1 ct/s, in line with the NICER filtering recommendations\footnote{Available here: \href{https://heasarc.gsfc.nasa.gov/docs/nicer/data_analysis/workshops/NICER-Workshop-Filtering-Markwardt-2021.pdf}{$\mathrm{https://heasarc.gsfc.nasa.gov/docs/nicer/data\_analysis/}$ $\mathrm{workshops/NICER\text-Workshop\text-Filtering\text-Markwardt\text-2021.pdf}$}}.
\\\\
Final data preparation was performed using \verb|nicerl3-spect| to extract the spectrum, with \texttt{SCORPEON} as the background model. The \texttt{SCORPEON} model is described in further detail in Subsection \ref{SCORPEON}. As part of the \verb|nicerl3| step, we generate a fittable \texttt{SCORPEON} background in the form of an analytical model defined in an XSPEC-readable script (rather than a fixed background as a .pha spectrum file). This loadfile contains both fixed (unvarying) model parameters determined by the telescope orientation, location, and other factors, as well as initial guesses and allowed ranges for the variable model parameters, including those corresponding to cosmic rays, trapped electrons, low-energy precipitating electrons, galactic halo X-rays, and LHB X-rays. \verb|nicerl3-spect| also generates the ancillary response and redistribution matrix files used in XSPEC data reduction to compensate for response effects in the NICER instrument.
\subsubsection{XSPEC}
Spectral fitting to the data was performed using XSPEC \citep{1996ASPC..101...17A}. We fit using a standard energy range for NICER data analysis of 0.3--10 keV. In all of the observations we used, the photon counts were sufficiently high (at least a few thousand) that no spectral rebinning was needed and we were able to use \(\chi^2\) as the fit statistic. After testing several models, we decided to fit both a \verb|tbabs×powerlaw| and a \verb|tbabs×(diskbb+powerlaw)| model as the best way to fit the source with the quality of the data that we had, as more directly physical and complex models (for example, an absorbed Comptonized blackbody like \verb|tbabs×simpl(diskbb)| or \verb|tbabs×compbb|) were degenerate and had poor fit statistics. In these models, \verb|tbabs| accounts for the total absorption column density between the telescope and the source, including intergalactic and galactic (NGC 300 and Milky Way) absorption\cprotect\footnote{The data quality was insufficient to separate different sources of absorption, which can be done for high-quality observations because of different chemical abundances from different sources. Therefore, based on the results of \cite{2018MNRAS.476L..45C}, we fixed the \(n_H\) parameter for \verb|tbabs| at \(0.11\times 10^{22}\ \mathrm{cm}^{-2}\).}. \verb|powerlaw| is a simple mathematical powerlaw, but primarily represents the emission from phenomena close to the central neutron star, such as Comptonization in the accretion column. \verb|diskbb| is a blackbody emission model with two parameters: the disk temperature and a normalization, which is physically associated with the size of the accretion disk. We fit the remaining two or four model parameters, as well as the six \texttt{SCORPEON} parameters which are free by default: nxb:4-6, nxb:12, sky:6, and sky:8, using a Goodman-Weare MCMC with 40 walkers and a length of 500,000 samples for the first model, and 1,000,000 samples for the second. In all plots and other analysis, we subsequently applied a burn-in of the first 20\% of samples to these chains. In addition, we account for the contribution of the contaminant source NGC 300 X-1, as discussed in Subsection \ref{contaminant}.
\subsubsection{SCORPEON Background Modeling\label{SCORPEON}}
\texttt{SCORPEON} is a parameter-based X-ray background model for the NICER instrument, released in 2022. As opposed to other models, which generate a fixed background file for the entire background to use in data reduction, \texttt{SCORPEON} generates predicted values for a parameterized background model. Several parameters are fixed at the generated value by default, but almost any component of the model can be fit for in XSPEC \citep{1996ASPC..101...17A} or PyXSPEC along with the spectral model for the source, allowing the background to be more precisely determined. This makes it possible to more precisely fit source models, especially for sources with relatively low flux. Therefore, the initial goal of this work was to redo the spectral analysis in Ray et al. using this model, with the goal of checking for spectral changes post-glitch (or lack thereof) as well as generally improving the data on the spectral evolution of ULX-1 during the observation period. 
\subsubsection{Contaminant Model\label{contaminant}}
To account for the contaminant source NGC 300 X-1 in our processing of the NICER data, we replicate the method described in \cite{2022ApJ...940..138N}. This involves the addition of a spectral model of X-1 to the global model being fitted in XSPEC. They created this model by fitting XMM-Newton observations, with the values listed in Table \ref{tab1}. 
\\\\
The XSPEC model fitted by \cite{2022ApJ...940..138N} for NGC 300 X-1 was \verb|tbnew(simpl(diskbb+Gaussian))×constant×constant|. \verb|tbnew| is identical to \verb|tbabs|, with a single parameter \(n_H\) representing the column density. \verb|simpl| is a multiplicative power law model representing the Comptonization of blackbody photons, with a photon index parameterizing the shape of the power law and a scattered fraction representing the fraction of photons which are scattered. \verb|Gaussian| is a gaussian absorption feature model, with a central energy, absorption line width, and normalization. The first constant accounts for the effect on flux of eclipses, discussed below, and the second constant accounts for calibration effects in the XMM instruments, which we ignore in our modeled spectrum for X-1.
\\\\
\cite{2022ApJ...940..138N} describes the presence of an on/off eclipse effect in NGC 300 X-1. In the off-eclipse mode, the spectral model has the normalization of the gaussian component set to zero. In the on-eclipse mode, the gaussian absorption is turned on, the hydrogen column density is reduced, and the entire model is multiplied by a constant factor of 0.50 to account for the decrease in flux caused by the eclipse. 
\\\\
Therefore, in our analysis of the NICER observations of NGC 300 ULX-1, we include a simulated spectrum of NGC 300 X-1 in the overall model being fitted. We first reference the central MJD of an observation to determine whether it is during an eclipse or not. We follow the eclipse timing described in \cite{2022ApJ...940..138N}, with \textit{P}\textsubscript{orb} = 32.788 ± 0.007 h, \textit{T}\textsubscript{0} = MJD 57493.476 ± 0.017, and orbital phases 0.15-0.70 considered as off-eclipse, and phases 0.70-1.15 as on-eclipse. We take the best fit value in Table \ref{tab1} for our simulated spectrum. While the error on these fits, particularly in the \verb|diskbb| normalization, is high, we still expect a substantial reduction in the effect of the contaminant on our results. We account for the contaminant by adding a fixed contaminant model (with parameters dependent on the orbital phase) to our overall model. Therefore, the total model being fitted in XSPEC is of the form \verb|source+background+contaminant|, where the source model parameters for ULX-1 are all free, except for fixed absorption, the \texttt{SCORPEON} background model has a mix of fixed and free parameters, and the contaminant model for X-1 from \cite{2022ApJ...940..138N} has only fixed parameters. Like \cite{2022ApJ...940..138N}, we do not compensate for any reduction in effective area of the NICER instrument due to off-angle vignetting for X-1, as the two sources are only \(\sim1.1'\) apart, corresponding to a less than 5\% decrease in effective area at 5 keV due to vignetting.\footnote{\href{https://heasarc.gsfc.nasa.gov/docs/nicer/data_analysis/workshops/NICER-CalStatus-Markwardt-2021.pdf}{\(\mathrm{https://heasarc.gsfc.nasa.gov/docs/nicer/data\_analysis}\) \(\mathrm{/workshops/NICER\text-CalStatus\text-Markwardt\text-2021.pdf}\)}} 
\begin{table}
\centering
\cprotect\caption{Best-fit Spectral Parameters found by \cite{2022ApJ...940..138N} from Simultaneously Fitting 0.3--10.0 keV XMM-Newton Spectra for the ``Off-eclipse'' and ``On-eclipse'' Components of NGC 300 X-1}
\begin{tabular}{ll}
\toprule

Parameter & Value \\
\midrule

\multicolumn{2}{l}{$\mathbf{Tied}$}\\
Photon Index & ${2.32}_{-0.04}^{+0.04}$ \\
Scattered Fraction & ${0.35}_{-0.10}^{+0.10}$ \\
$T_{\mathrm{in}}\ \mathrm{(keV)}$& ${0.112}_{-0.013}^{+0.017}$ \\
norm (diskbb) $\left(\left(\frac{R_{\mathrm{in}}}{D_{10}}\right)^2 \cos(\theta)\right)$& ${104}_{-61}^{+151}$ \\

\multicolumn{2}{l}{$\mathbf{Constants}$}\\
Flux & ${0.50}_{-0.02}^{+0.03}$ \\
MOS1 & ${1.08}_{-0.03}^{+0.03}$ \\
MOS2 & ${1.14}_{-0.03}^{+0.03}$ \\

\multicolumn{2}{l}{$\mathbf{On-Eclipse}$}\\
$n_{\mathrm{H}}$ $10^{22}\ \mathrm{cm}^{-2}$& ${0.082}_{-0.017}^{+0.027}$ \\

\multicolumn{2}{l}{$\mathbf{Off-Eclipse}$}\\
$n_{\mathrm{H}}$ $10^{22}\ \mathrm{cm}^{-2}$& ${0.10}_{-0.02}^{+0.03}$ \\
LineE (keV) & ${0.949}_{-0.013}^{+0.012}$ \\
Sigma (keV) & ${0.089}_{-0.014}^{+0.016}$ \\
norm (Gauss) (photons s$^{-1}$ cm$^{-2}$)& ${1.40}_{-0.18}^{+0.21}\times 10^{-5}$ \\

C-stat/d.o.f. & 693.92/550 \\
\bottomrule
\end{tabular}

\label{tab1}
\end{table}
\subsubsection{Flux Calculation}
We used pyXSPEC to create a simulated source model for the values in each sample of each MCMC chain, from which we calculated the implied absorbed 0.3--10 keV flux. Thus, we produced 500,000-1,000,000 flux samples for each observation that reflected the results of the MCMCs, and therefore could be used to infer the posterior distribution of the flux. We similarly applied a burn-in of 20\% to all analysis of these flux values.
\subsection{Swift Data and Spectral Analysis}
\subsubsection{Swift XRT Observations}
To supplement the NICER data, we also analyze 49 Swift XRT observations of NGC~300~ULX-1, again retrieved through the HEASARC archive, with OBSIDs 00049834018-68. The observations lasted from 12 April to 17 October 2018, a period of 188 days. Almost all of the observations had exposure times of \(\sim5\) ks, equivalent to the on-source time for 4 orbits of the telescope. 
\\\\
All observations were made in Swift's Photon Counting (PC) mode, which produces full, 23.6\(\times\)23.6 arcminute images of its target, with 2.5 s time resolution and full energy resolution. Swift XRT's current spectral resolution (weakened due to degradation since its launch) is 260 eV at 6 keV, and its 5\(\sigma\) sensitivity is \(8\times10^{-14} \ \mathrm{erg}\ \mathrm{cm}^{-2}\  \mathrm{s}^{-1}\) for a 10 ks exposure. 
\\\\
While Swift has inferior sensitivity, timing, and spectral resolution to NICER, it has the advantage of being an imaging instrument. This allows us to isolate the contaminant source NGC~300~X-1 and directly measure the uncontaminated flux from NGC~300~ULX-1. Therefore, the inclusion of these data provides a useful and less methodologically complicated check on our analysis of the NICER data described in Subsection \ref{NICERmethods}. It also allows us to more closely track the evolution of the source flux during periods when NICER observations were infrequent. 
\subsubsection{Swift Data Reduction}
We retrieved the Swift XRT data in partially reduced form, with the event files pre-calibrated and screened (``Level 2'' in the XRT pipeline). To finish preparing the data, we first processed the longest-exposure observation in XSELECT, extracting an image. We created circular regions in DS9, isolating the source, contaminant, and background components. We then used these source regions to process all of the observations using HEASoft's \verb|xrtproducts| tool, creating spectra, light curves, .pha, and .arf files for the source, contaminant, and background of each observation. 
\\\\
The Swift observations have low photon counts, ranging from 395 down to 5 photons per observation, with the latest observations having the lowest counts. This makes fitting with the Gaussian \(\chi^2\) statistic impossible, as the Swift data contains many energy bins with 1 or 0 photons, while fitting with \(\chi^2\) requires at least 20 photons per bin. We use C-stat instead \citep{1979ApJ...228..939C}. We also set a minimum of 50 counts per observation to maintain a minimum quality of fits. While most of the observations have more than the 50 photons needed to fulfill this requirement, some do not. Therefore, we combine any observation with less than 50 photons with the observation observed closest in time, using the \verb|mathpha| tool. We combine the series of observations taken near the end of 2018, which have much less than 50 photons, into a single .pha file, and do the same for their backgrounds. We then generate rebinned versions of these groupings, and the remaining original spectrum files, according to the scheme above and using the \verb|grppha| command.
\subsubsection{Swift Spectral Analysis}
We fit the processed Swift data with a \verb|tbabs×powerlaw| model in XSPEC. We again freeze \verb|tbabs|'s \(n_H\) at \(0.11\times10^{22}\ \mathrm{cm^{-2}}\). We fit this model to the XRT data using XSPEC's default \verb|fit| command, adopting an energy range of 0.5-10 keV. We then directly calculate the flux and its error bars using the covariance matrix of the fit. 
\\\\
We also calculate the flux of NGC 300 X-1 for each observation. Rather than fitting a spectral model, which would be made difficult by the low photon counts from this source, we calculate the flux implied by the count rates using a fixed version of the model from \cite{2022ApJ...940..138N} described above. They find no evidence for significant variability in X-1, which makes this method of flux calculation acceptable.
\section{Spectral Analysis\label{results}}
\subsection{NICER Fit Results}
\subsubsection{Powerlaw Model}
\begin{figure}
    \centering
    \includegraphics[width=0.9\linewidth]{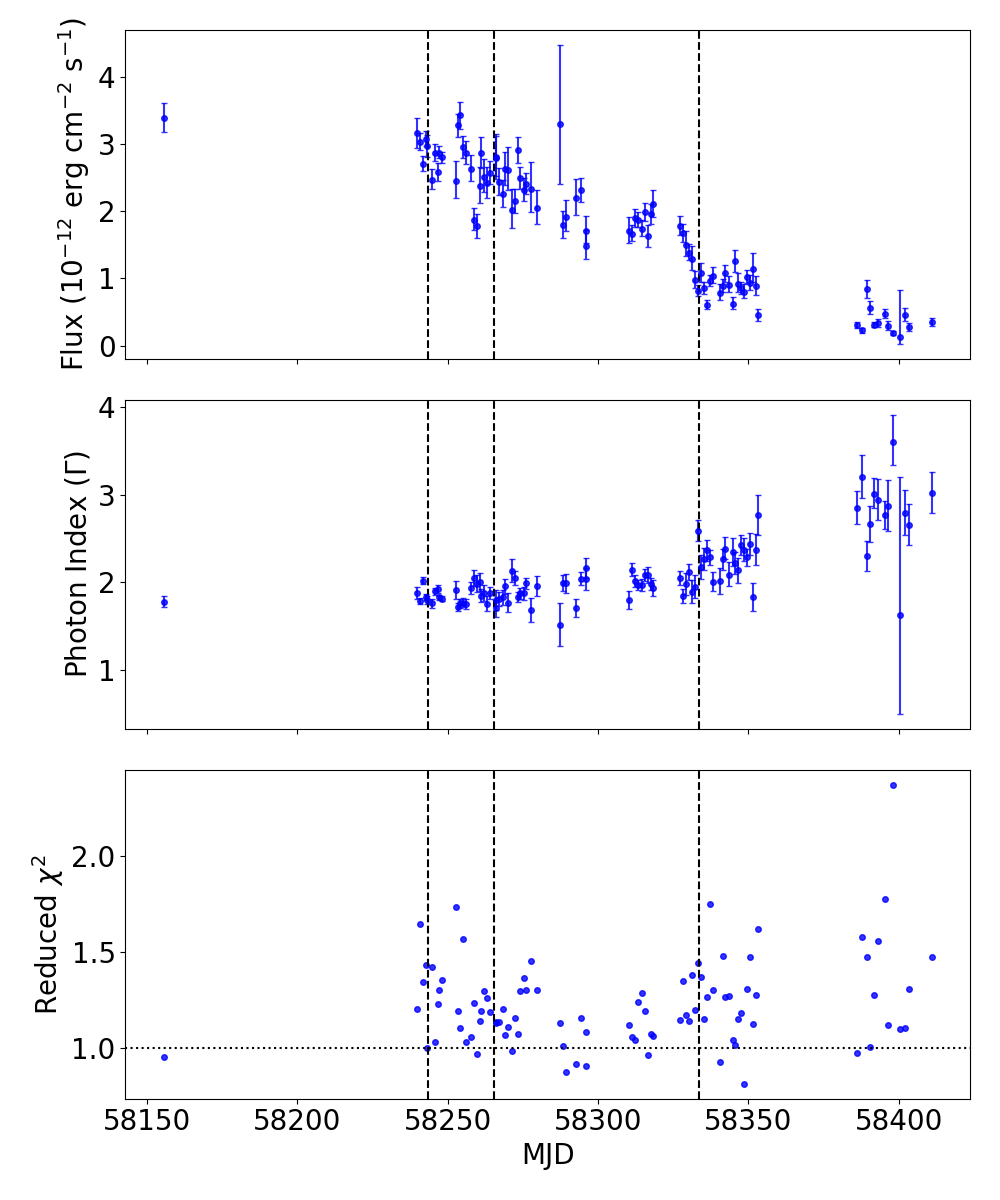}
    \cprotect\caption{Plot of the best fit flux, photon index, and reduced chi-squared (equal to \(\chi^2/ \mathrm{DOF} \), where DOF refers to the total degrees of freedom for the fit) for a \verb|tbabs(powerlaw)| model and \texttt{SCORPEON} background fitted to the NICER data by MCMC, with the inclusion of a model spectrum of the contaminant NGC 300 X-1. The vertical dashed lines indicate the glitch epochs reported by \cite{2019ApJ...879..130R}. The \(n_H\) parameter in \verb|tbabs| was frozen at \(0.11\times10^{22}\ \mathrm{atoms}\ \mathrm{cm}^{-2}\). The plot demonstrates a decrease in flux by more than an order of magnitude over the course of 2018. In addition, the photon index of the source increased during this period, corresponding to a softening of the observed spectra. Finally, the reduced chi-squared values indicate reasonable fits, and are similar to or better than the statistical tests of the fits in previous studies of ULX-1.}
    \label{NICERSimple}
\end{figure}

\begin{figure}
    \centering
    \includegraphics[width=0.9\linewidth]{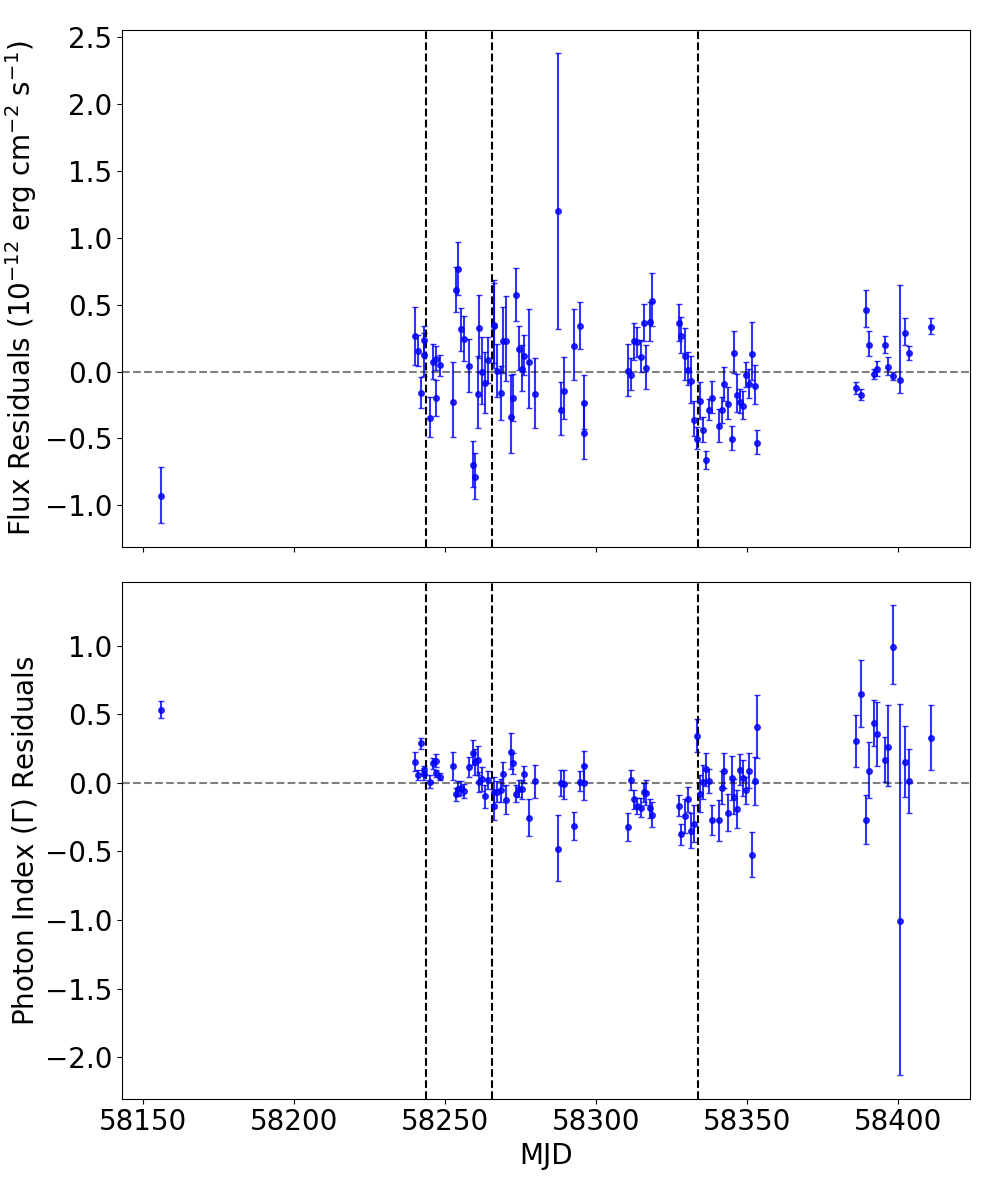}
    \cprotect\caption{Plot of the residuals of a linear fit to the absorbed flux and photon index values from the NICER data with an absorbed powerlaw model. The vertical dashed lines indicate the glitch epochs reported by \cite{2019ApJ...879..130R}. The line of best fit for the flux values has a slope of \(-1.69\times10^{-2}\ \mathrm{erg}\ \mathrm{cm}^{-2}\ \mathrm{s}^{-1}\ \mathrm{day}^{-1}\). The line of best fit for the photon index values has a slope of \(5.72\times10^{-3}\ \mathrm{day}^{-1}\). The plot shows that, especially for flux, the spectral evolution of the source was not smoothly linear, but that the overall trend is approximately linear.} 
    \label{NICERSimpleResiduals}
\end{figure}

First, we plot in Fig. \ref{NICERSimple} the best fit spectral parameters for the simple absorbed powerlaw model that we fitted to the NICER data. The figure shows the dramatic decrease in flux over the course of the observations that was reported by \cite{2019ApJ...879..130R} and \cite{2019MNRAS.488.5225V}. Furthermore, this decline in flux is clearly neither smooth nor monotonic, with significant variability in the flux from observation to observation. In addition, the photon index slowly increased during 2018, and especially in the later observations, corresponding to a softening of the spectra. Finally, the \(\chi^2\) values plotted in the bottom panel of the figure are comparable to or better than those of previous work, indicating that the fits remained statistically sound despite the introduction of additional degrees of freedom through \texttt{SCORPEON} and the inclusion of the contaminant.
\\\\
Next, we show the residuals to a linear fit to the absorbed flux and photon index of this data set in Fig. \ref{NICERSimpleResiduals}. The residuals show further evidence against smooth linear evolution, with many data points several standard deviations away from zero. 

\subsubsection{Powerlaw+Disk Blackbody Model}
\begin{figure}
    \centering
    \includegraphics[width=0.9\linewidth]{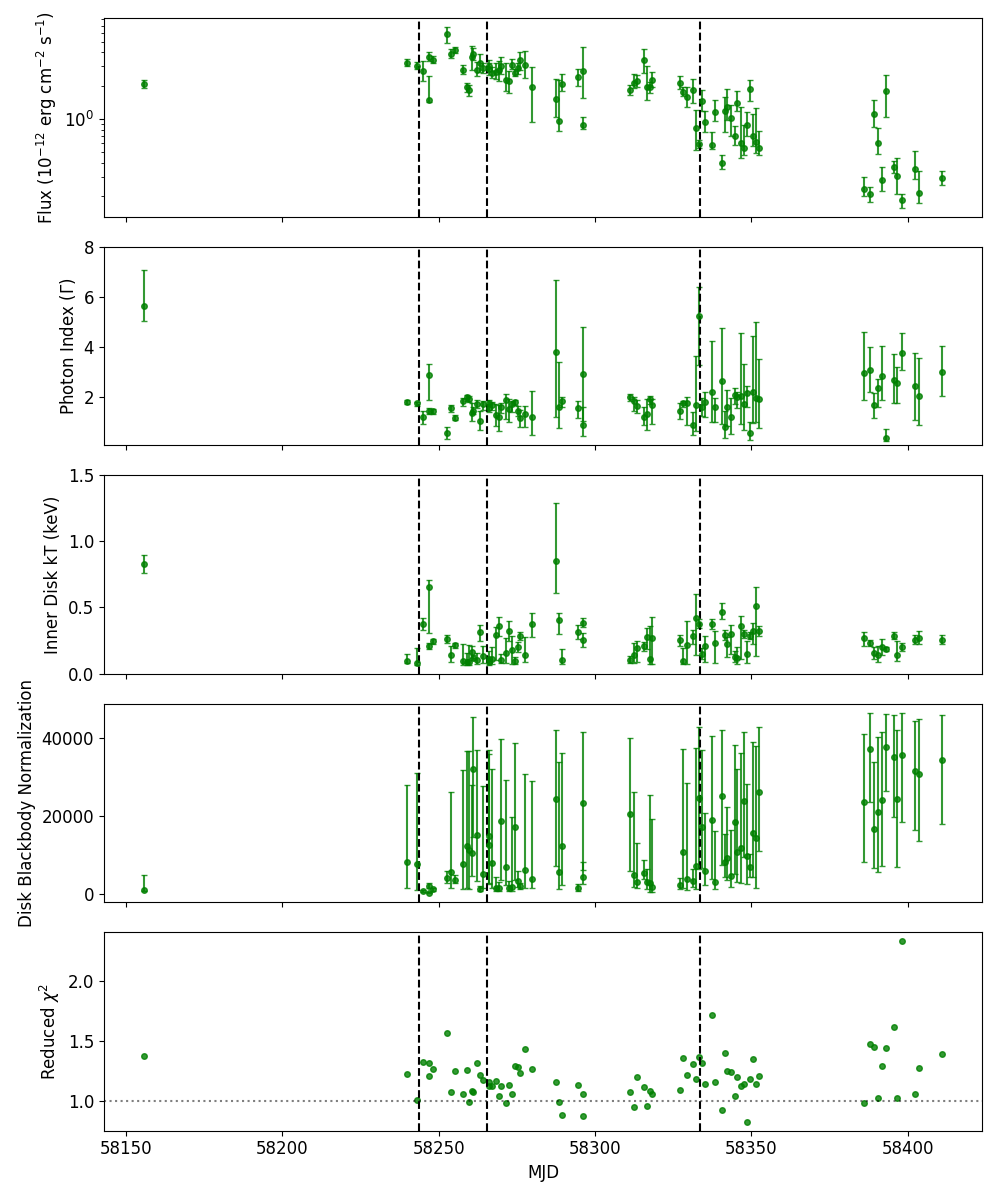}
    \cprotect\caption{Plot of the best fit flux, photon index, disk temperature, disk normalization, and reduced chi-squared (equal to \(\chi^2/ \mathrm{DOF} \)) for a \verb|tbabs(powerlaw+diskbb)| model and \texttt{SCORPEON} background fitted to the NICER data by MCMC, with the inclusion of a model spectrum of the contaminant NGC 300 X-1. The vertical dashed lines indicate the glitch epochs reported by \cite{2019ApJ...879..130R}. The \(n_H\) parameter in \verb|tbabs| was frozen at \(0.11\times10^{22}\ \mathrm{atoms}\ \mathrm{cm}^{-2}\). The plot demonstrates the same decrease in flux and increase in photon index as the absorbed powerlaw model. The disk parameters are poorly fitted and inconclusive. Finally, the reduced \(\chi^2\) values indicate that this model had no significant difference in goodness of fit compared to the absorbed powerlaw model.} 
    \label{NICERComplex}
\end{figure}

\begin{figure}
    \centering
    \includegraphics[width=0.9\linewidth]{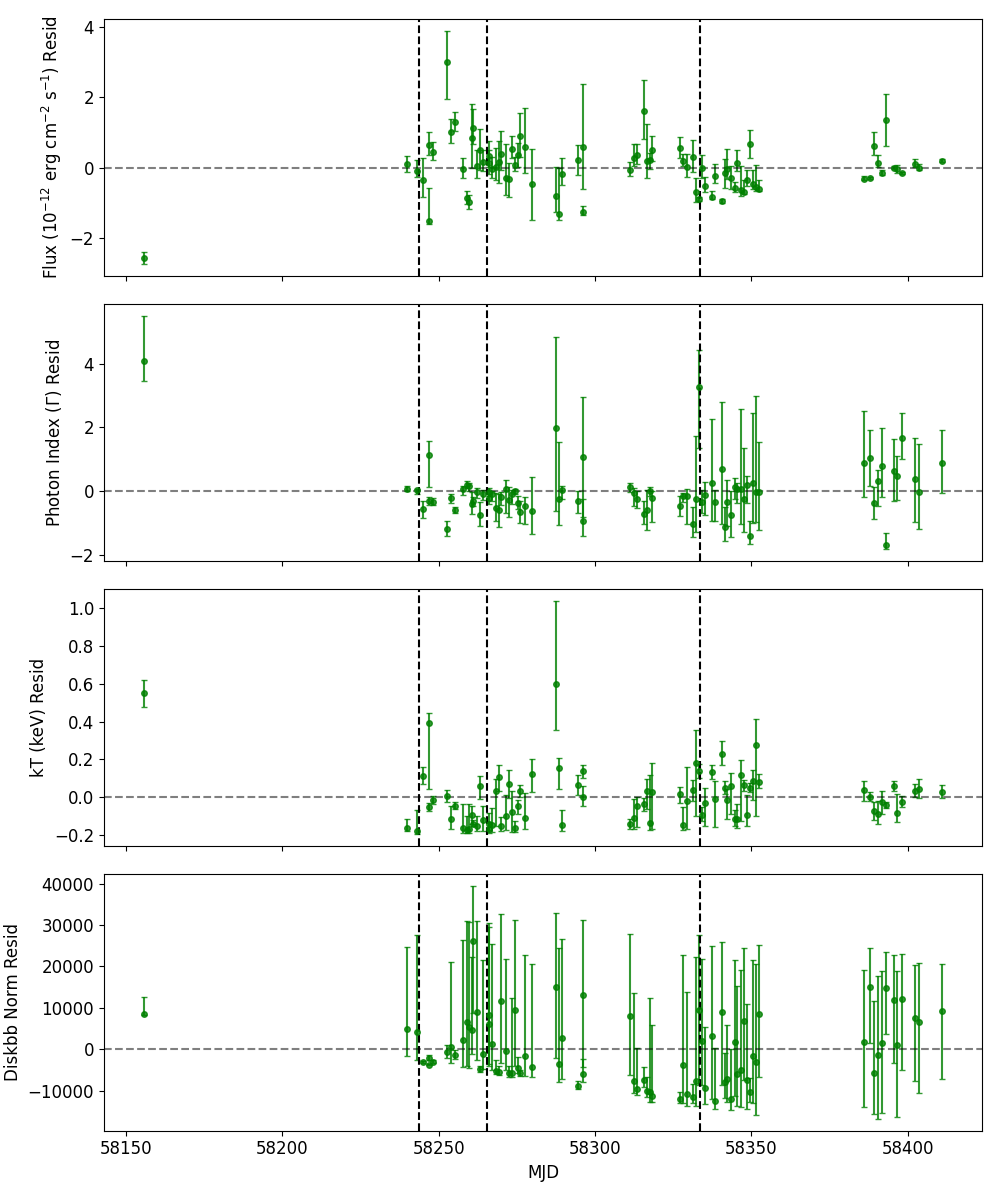}
    \cprotect\caption{Plot of the residuals of a linear fit to the absorbed flux and photon index values from the NICER data with an absorbed powerlaw+disk blackbody model. The vertical dashed lines indicate the glitch epochs reported by \cite{2019ApJ...879..130R}. The line of best fit for the flux values has a slope of \(-1.15\times10^{-2}\ \mathrm{erg}\ \mathrm{cm}^{-2}\ \mathrm{s}^{-1}\ \mathrm{day}^{-1}\). The line of best fit for the photon index values has a slope of \(7.14\times10^{-3}\  \mathrm{day}^{-1}\). The line of best fit for the disk temperature values has a slope of \(5.36\times10^{-4}\ \mathrm{keV}\ \mathrm{day}^{-1}\). The line of best fit for the disk normalization values has a slope of \(129\  \mathrm{day}^{-1}\).  The plot shows that, especially for flux, the spectral evolution of the source was not smoothly linear, but that the overall trend is approximately linear.} 
    \label{NICERComplexResiduals}
\end{figure}

Next, we show in Fig. \ref{NICERComplex} the best fit spectral parameters for the absorbed powerlaw+disk blackbody model that we fitted to the NICER data. The figure again tracks a decrease in flux and increase in spectral index. Both the disk temperature and normalization are poorly constrained, though with visible overall trends. Finally, the chi-squared values indicate no significant difference between the goodness of fit of the powerlaw vs. powerlaw+disk blackbody models.
\
\\\\
We again show the residuals of a linear fit to these data in Fig. \ref{NICERComplexResiduals}. The flux residuals again show a lack of smooth adherence to the linear model, while the disk components are again not very conclusive, though notably the best fit slopes for both disk temperature and disk normalization are positive.\footnote{While the disk normalization residuals appear to show the lower-error data points not following this slope, plotting only the low error points shows the normalization still increasing over time, but with a shallower slope.}

\subsection{Swift Fit Results}
\begin{figure}
    \centering
    \includegraphics[width=0.9\linewidth]{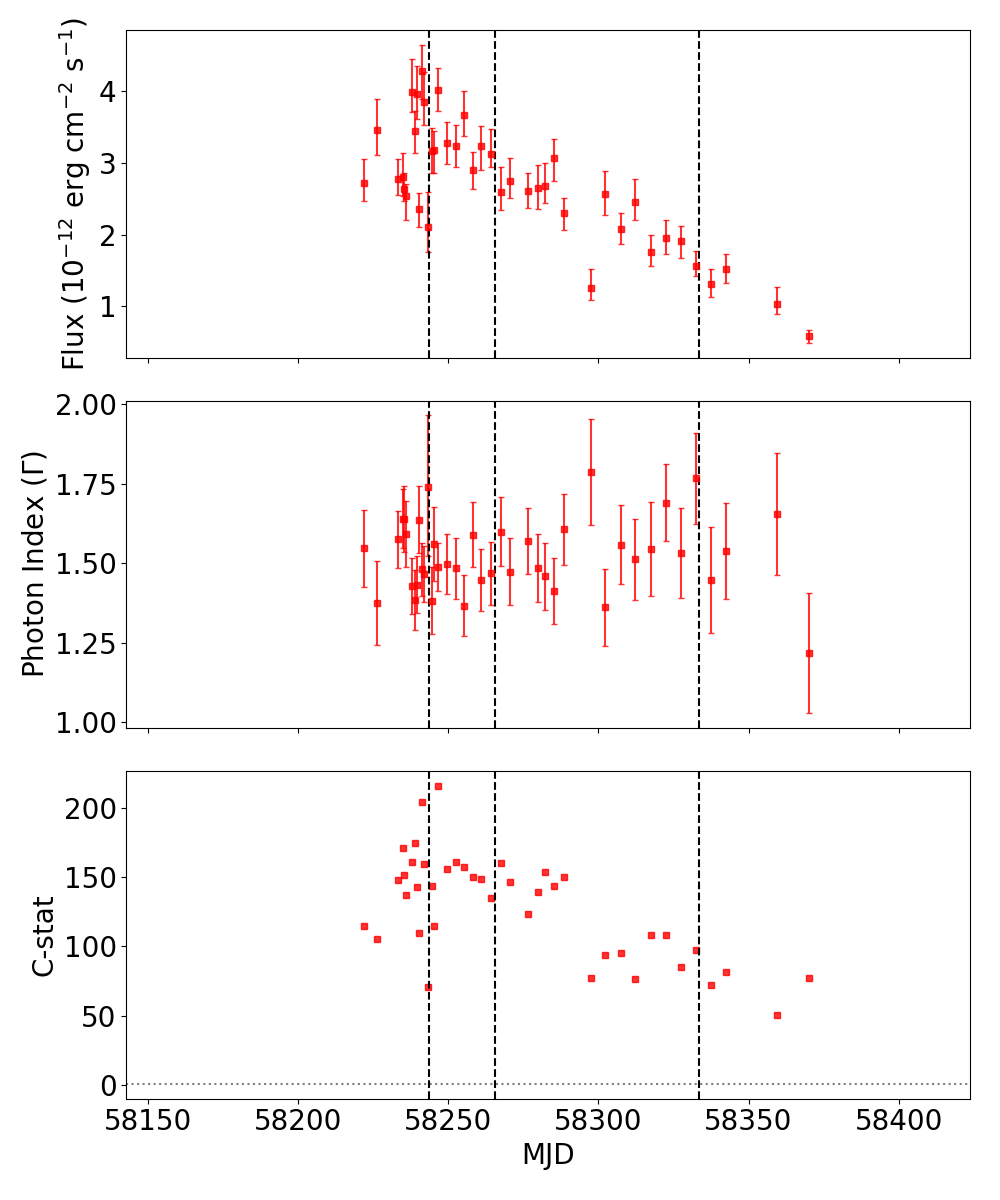}
    \cprotect\caption{Plot of the best fit flux, photon index, and C-stat for a \verb|tbabs(powerlaw)| model fitted to the Swift data. The vertical dashed lines indicate the glitch epochs reported by \cite{2019ApJ...879..130R}. The \(n_H\) parameter in \verb|tbabs| was frozen at \(0.11\times10^{22}\ \mathrm{atoms}\ \mathrm{cm}^{-2}\). The plot clearly confirms the reduction in flux observed in the NICER data. The Swift data covers a shorter range of dates than the NICER data, and so does not show an appreciable increase in photon index, which started in the NICER data after the end of the Swift observations. Finally, the C-stat values plotted in the bottom of the figure indicate a declining fit quality over the observing period as the source dimmed.}
    \label{Swift}
\end{figure}

\begin{figure}
    \centering
    \includegraphics[width=0.9\linewidth]{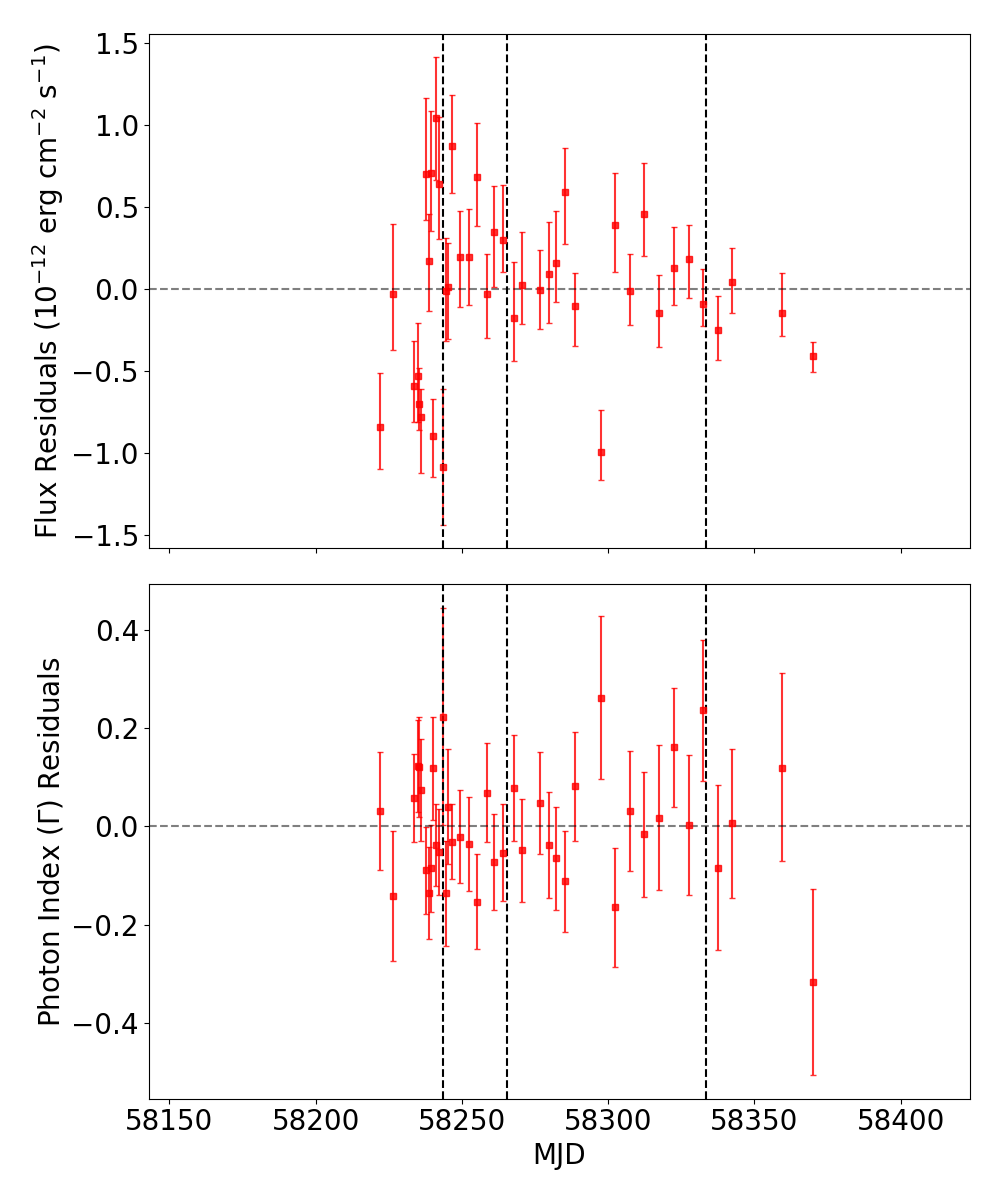}
    \cprotect\caption{Plot of the residuals of a linear fit to the absorbed flux and photon index values from the Swift data. The vertical dashed lines indicate the glitch epochs reported by \cite{2019ApJ...879..130R}. The line of best fit for the flux values has a slope of \(-1.49\times10^{-2}\ \mathrm{erg}\ \mathrm{cm}^{-2}\ \mathrm{s}^{-1}\ \mathrm{day}^{-1}\). The line of best fit for the photon index values has a slope of \(-9.1\times10^{-5}\ \mathrm{day}^{-1}\). Compared to the NICER residuals, the Swift data shows a closer adherence to the linear fit, though this is at least in part due to larger error bars, and has exceptions, especially early in the flux measurements.} 
    \label{SwiftResiduals}
\end{figure}

We also plot in in Fig. \ref{Swift} the best fit spectral parameters for the simple absorbed powerlaw model that we fitted to the Swift data. The figure again follows the decrease in flux traced by the NICER data. The photon index shows an absence of the upward trend that was visible in the NICER data, though this may be partially caused by the shorter time span and larger error bars in the Swift data. Finally, the C-stat values plotted in the bottom of the figure indicate a declining fit quality over the observing period as the source dimmed. Overall, while there are some differences due to either systematic errors in one or both of the telescopes or error added due to the different processing methods of the two data sets, the Swift data acts as a positive sanity check on the NICER data, ruling out major systematic issues in the data collection or analysis.
\\\\
Next, we show the residuals to a linear fit to the absorbed flux and photon index of this data set in Fig. \ref{SwiftResiduals}. The Swift residuals, in contrast to those of NICER, show reasonably close adherence to the linear model, though this is helped by the larger error bars.

\subsection{Comparison between NICER and Swift results}
\begin{figure}
    \centering
    \includegraphics[width=0.9\linewidth]{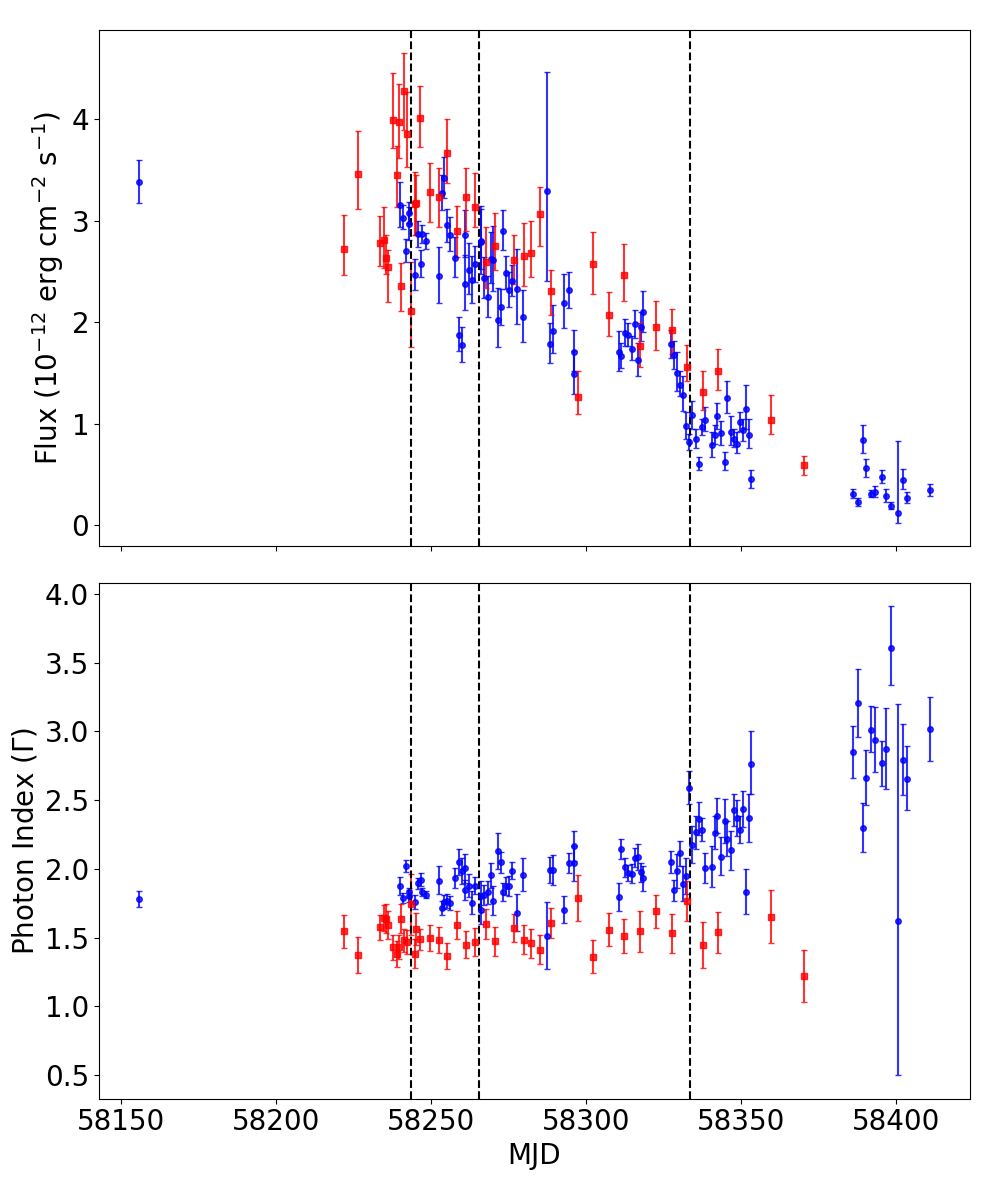}
    \cprotect\caption{Comparison of the best fit flux and photon index values of the \verb|tbabs(powerlaw)| models fitted to the NICER and Swift data. The vertical dashed lines indicate the glitch epochs reported by \cite{2019ApJ...879..130R}. The flux measurements are in general agreement, showing the decrease in flux during 2018 and demonstrating the absence of major systematic issues in the instrument, data reduction, or spectral analysis for either Swift or NICER. However, there is a visible disagreement between the two instruments in the measurement of the photon index, suggesting some systematic error or other cause in this respect.}
    \label{NICERSwiftCompare}
\end{figure}

\begin{figure}
    \centering
    \includegraphics[width=0.9\linewidth]{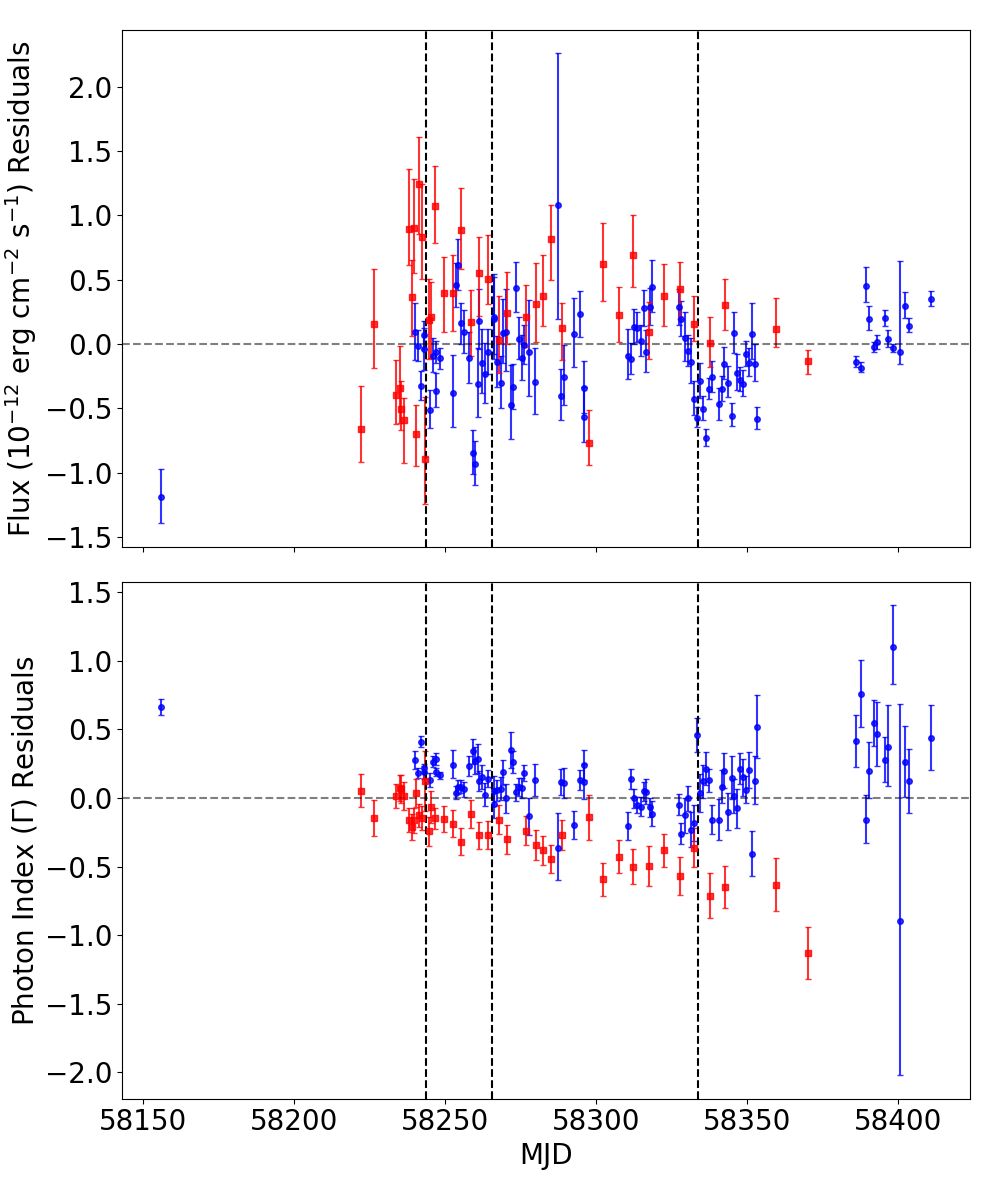}
    \cprotect\caption{Plot of the residuals of a linear fit to the combination of the NICER and Swift data sets that were fitted with an absorbed powerlaw model. The vertical dashed lines indicate the glitch epochs reported by \cite{2019ApJ...879..130R}. The line of best fit for the flux values has a slope of \(-1.81\times10^{-2}\ \mathrm{erg}\ \mathrm{cm}^{-2}\ \mathrm{s}^{-1}\ \mathrm{day}^{-1}\). The line of best fit for the photon index values has a slope of \(6.19\times10^{-3}\ \mathrm{day}^{-1}\). Because of the larger number of observations and lower error bars in the NICER data, it mostly dominated the fit, causing the average of the Swift data to deviate from zero. This effect further highlights the difference in the evolution of photon index in the NICER data compared to the Swift data.} 
    \label{NICERSwiftCompareResiduals}
\end{figure}

Finally, as the NICER and the Swift data sets were both fit with an absorbed powerlaw model, we are able to plot the two simultaneously for comparison, as shown in Fig. \ref{NICERSwiftCompare}. The flux measurements show general agreement, though there is a larger spread early on in the Swift data. In contrast, the photon index values disagree somewhat, with Swift consistently measuring lower values (corresponding to a harder spectrum), and no upward trend. The difference could arise from the different methods of data reduction, including different background subtraction methods. 
\\\\
We also plot the residuals of a linear fit to this combined data set in Fig. \ref{NICERSwiftCompareResiduals}. This figure further highlights the relative agreement on flux, and the disagreement on photon index, especially its evolution. 
\\\\
While there were only 4 pairs of observations for which there was significant simultaneous exposure time between NICER and Swift, we performed a joint fitting of an absorbed powerlaw model using both sets of data for these observations. We found the resulting best-fit spectral parameters to be generally consistent with both individual fits, though with a preference for NICER’s higher photon index in the only pair late enough in the outburst to strongly differentiate between the photon indices predicted by the NICER-only and Swift-only fits.

\section{Interpretation\label{analysis}}
\subsection{Search for Glitch-Induced Spectral Changes}
\begin{figure}
    \centering
    \includegraphics[width=0.9\linewidth]{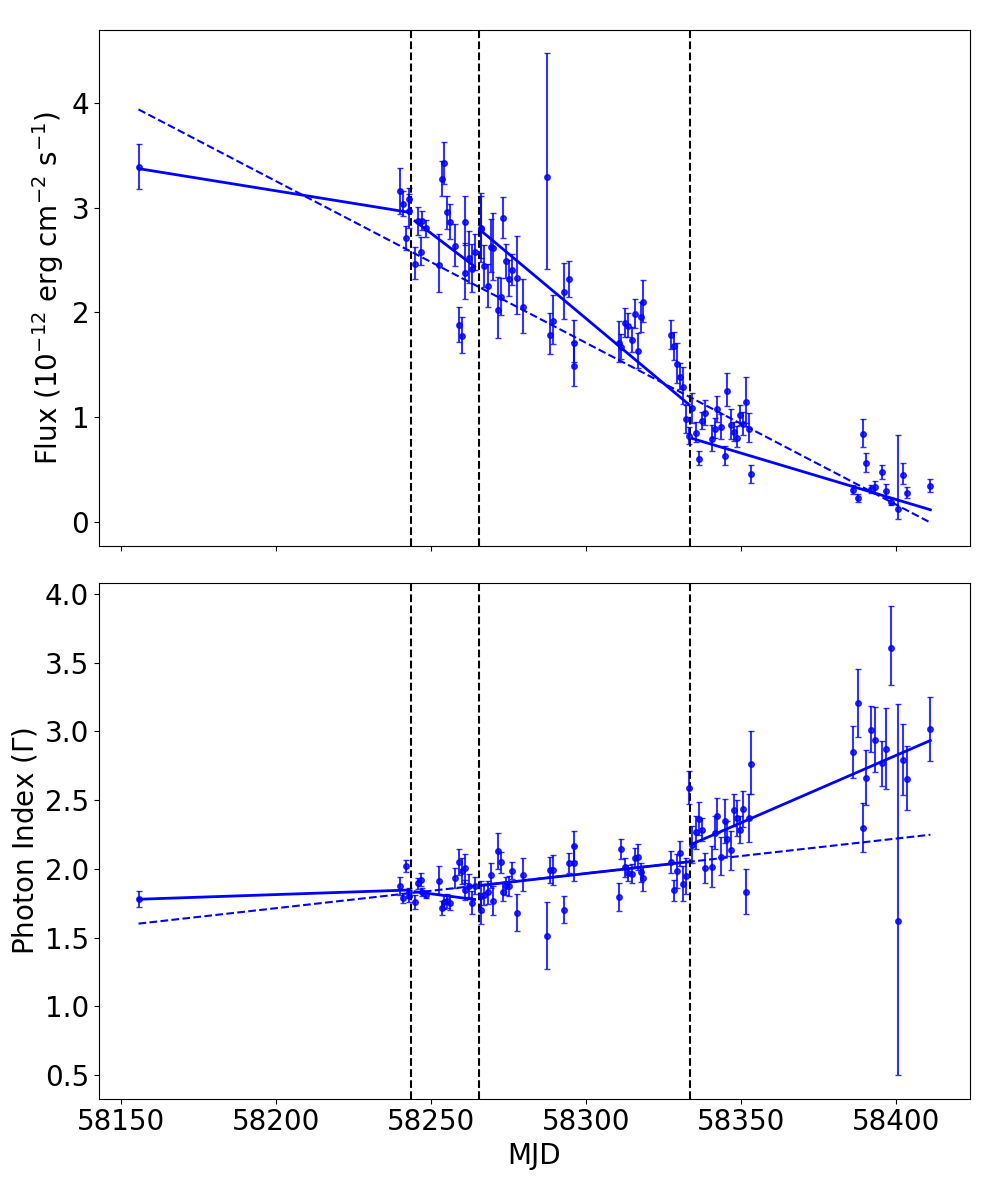}
    \cprotect\caption{Plot of the NICER spectral parameters for the absorbed powerlaw model, along with both global linear fits and piecewise linear fits, separated at each glitch. The vertical dashed lines indicate the glitch epochs reported by \cite{2019ApJ...879..130R}. For the flux, the piecewise model is preferred, with \(\Delta \mathrm{BIC}=16.97\). For the photon index, the piecewise model is also preferred, with \(\Delta \mathrm{BIC}=27.92\). } 
    \label{NICERSimpleFits}
\end{figure}
\begin{figure}
    \centering
    \includegraphics[width=0.9\linewidth]{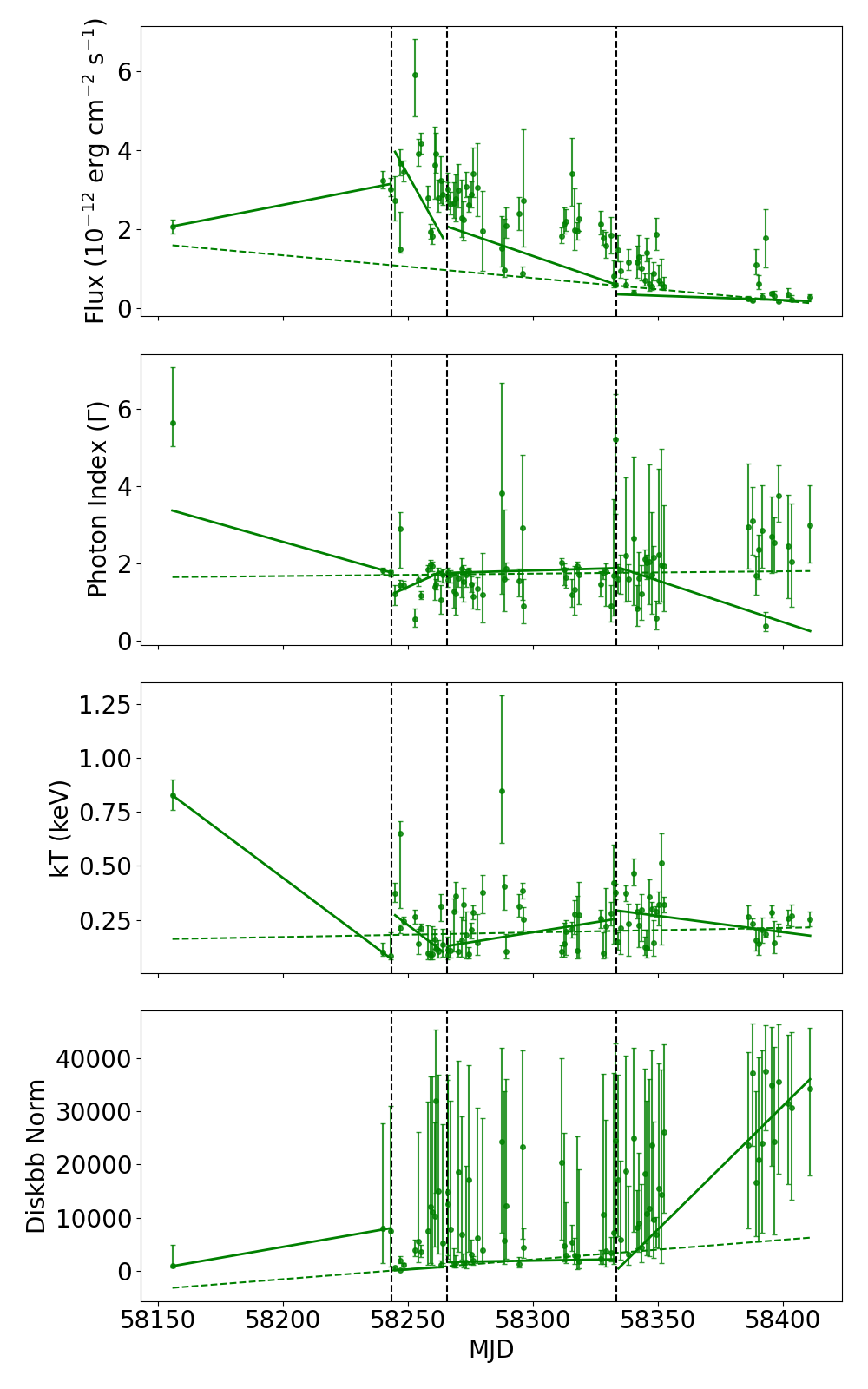}
    \cprotect\caption{Plot of the NICER spectral parameters with the absorbed powerlaw+disk blackbody model, along with both global linear fits and piecewise linear fits, separated at each glitch. The vertical dashed lines indicate the glitch epochs reported by \cite{2019ApJ...879..130R}. For the flux, the piecewise model is preferred, with \(\Delta \mathrm{BIC}=72.10\). For the photon index, the piecewise model is preferred, with \(\Delta \mathrm{BIC}=47.30\). For the disk temperature, the global linear fit is preferred, with \(\Delta \mathrm{BIC}=-15.88\). For the disk normalization, the global linear fit is preferred, with \(\Delta \mathrm{BIC}=-8.41\).} 
    \label{NICERComplexFits}
\end{figure}
\begin{figure}
    \centering
    \includegraphics[width=0.9\linewidth]{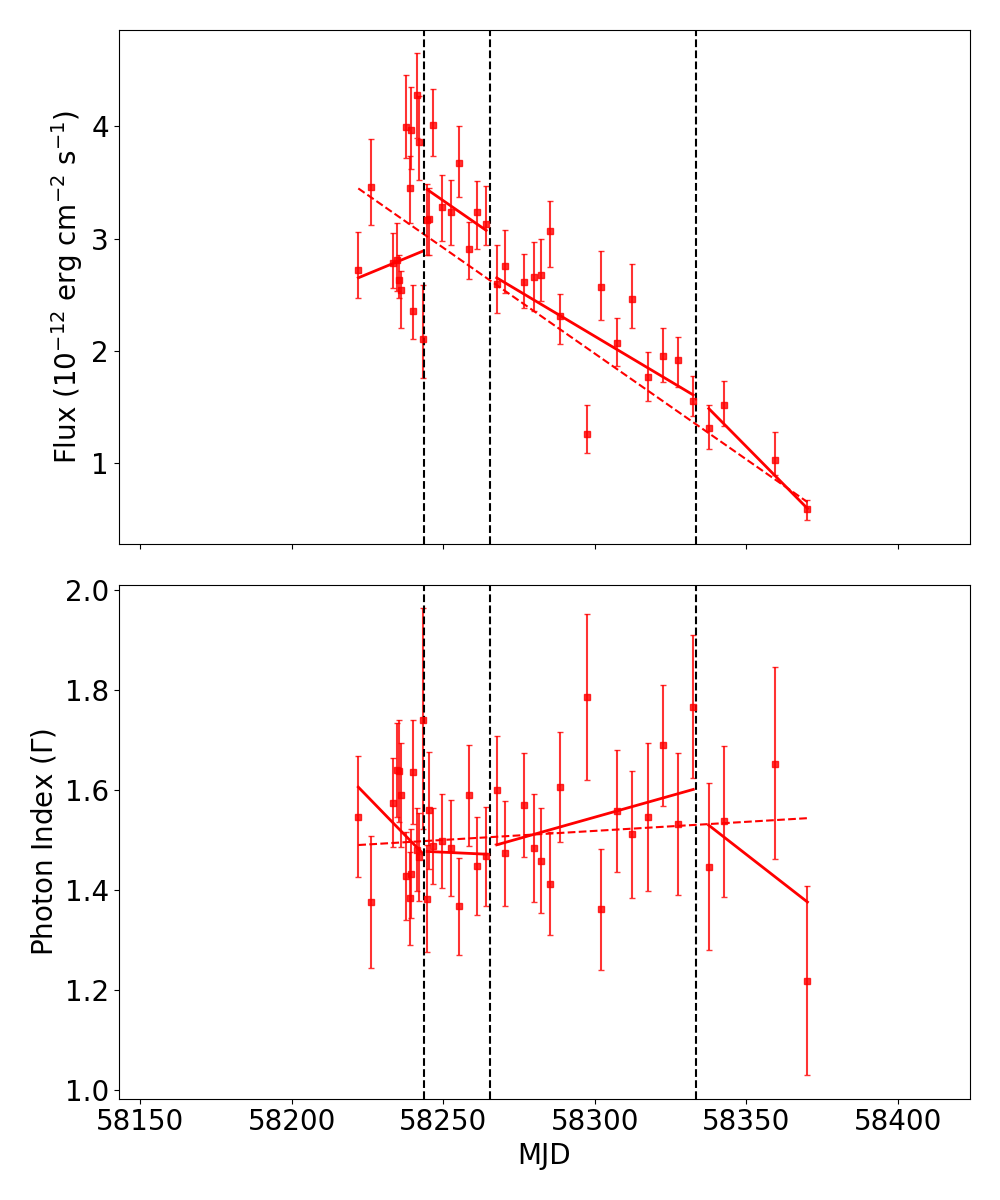}
    \cprotect\caption{Plot of the Swift spectral parameters, along with both global linear fits and piecewise linear fits, separated at each glitch. The vertical dashed lines indicate the glitch epochs reported by \cite{2019ApJ...879..130R}. For the flux, the global linear fit is preferred, with \(\Delta \mathrm{BIC}=-1.54\). For the photon index, the global linear fit is also preferred, with \(\Delta \mathrm{BIC}=-10.37\). } 
    \label{SwiftFits}
\end{figure}
\begin{figure}
    \centering
    \includegraphics[width=0.9\linewidth]{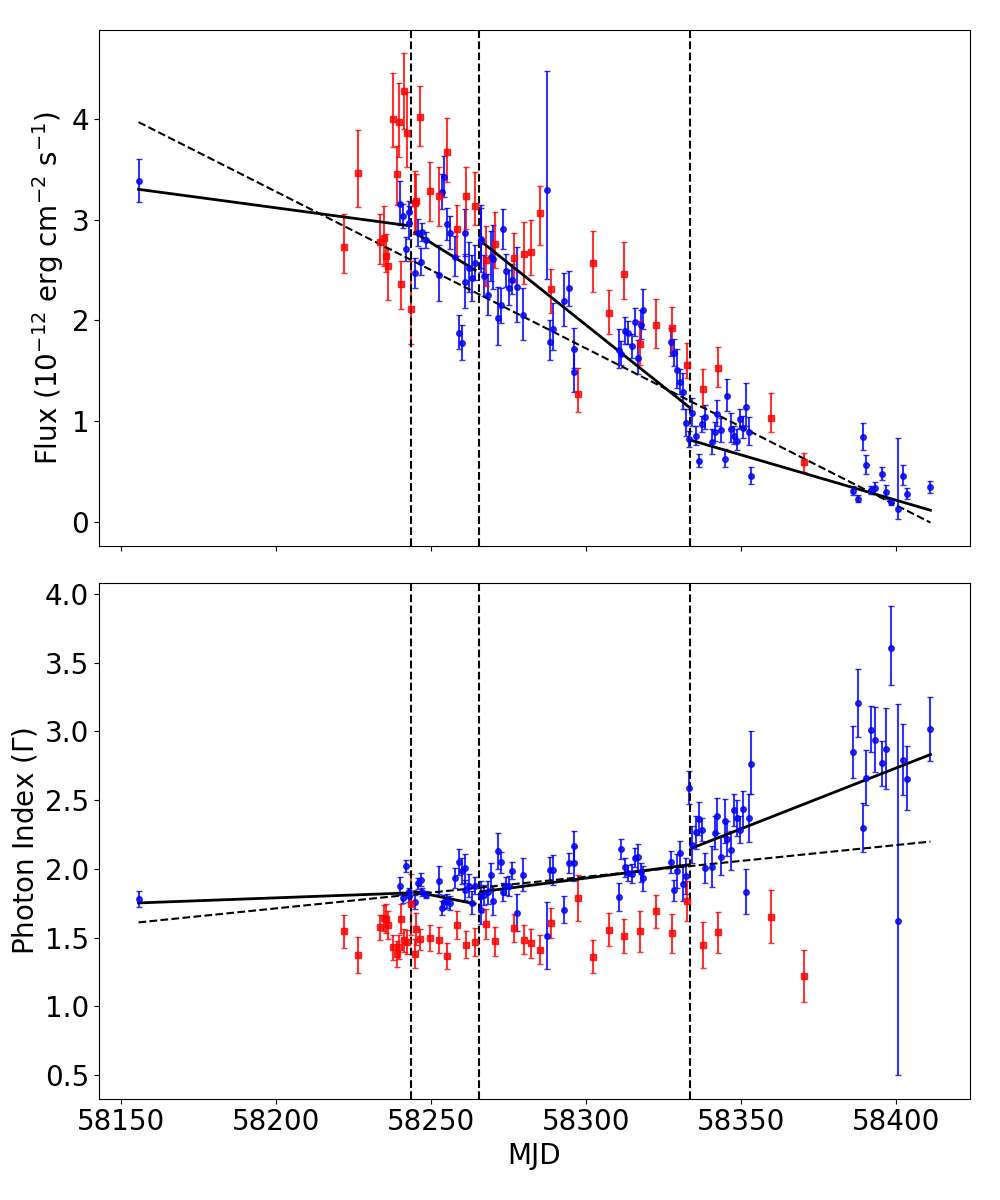}
    \cprotect\caption{Plot of the NICER and Swift spectral parameters with the absorbed powerlaw models, along with both global linear fits and piecewise linear fits, separated at each glitch. The vertical dashed lines indicate the glitch epochs reported by \cite{2019ApJ...879..130R}. For the flux, the piecewise model is preferred, with \(\Delta \mathrm{BIC}=29.03\). For the photon index, the piecewise model is also preferred, with \(\Delta \mathrm{BIC}=6.65\). } 
    \label{CombinedFits}
\end{figure}
In order to assess whether there were any changes in the spectral evolution of the source following glitches, we compare the goodness of fit of a simple linear fit to a piecewise linear fit with four linear trends separated by the three glitches. Plots comparing these fits for both NICER models, the Swift model, and the combined NICER and Swift data are visible in Figs. \ref{NICERSimpleFits}-\ref{CombinedFits}. For the flux and photon index, the piecewise fits are statistically preferred by a Bayesian Information Criterion (BIC) test in the NICER data, while the global linear fit is preferred in the Swift data. The preference for a piecewise fit in the NICER data cannot however be treated as a confirmation that the glitches had some effect on the spectral evolution. As noted previously, the spectral data is characterized by a lack of smooth evolution, especially for the fits to the NICER data. Therefore, the preference for piecewise fits to the NICER data probably only reflects the fact that a global linear fit does not describe the data well, rather than any evolution induced by glitches. Furthermore, it is important to note that the components of the piecewise fits do not show any universal change in fit parameters after glitches: there are both increases and decreases in both slope and intercept for different glitches and different data sets. 
\\\\
\begin{table}
\centering
\caption{Residuals (in units of $\sigma$) from simple linear fit for Glitch 1 (MJD 58243.515).}
\begin{tabular}{lcccc}
\toprule
Parameter & -2 ($\sigma$)& -1 ($\sigma$)& +1 ($\sigma$)& +2 ($\sigma$)\\
\midrule
NICER PL Flux& 2.33 & 4.64 & -0.64 & 2.47 \\
NICER PL $\Gamma$& -0.45 & 0.26 & -1.39 & 1.67 \\
NICER DBB Flux& 5.41 & 6.26 & 0.75 & 4.42 \\
NICER DBB $\Gamma$& -0.18 & 1.61 & -1.90 & 0.83 \\
NICER DBB kT& -0.33 & $\infty$& 2.88 & 0.40 \\
NICER DBB Norm& 1.36 & 0.52 & 2.97 & 1.22 \\
Swift Flux & 2.95 & 3.83 & 0.81 & 0.95 \\
Swift $\Gamma$& -1.14 & 0.76 & -1.10 & -0.14 \\
\bottomrule
\end{tabular}
\label{Glitch1}
\end{table}

\begin{table}
\centering
\caption{Residuals (in units of $\sigma$) from simple linear fit for Glitch 2 (MJD 58265.500).}
\begin{tabular}{lcccc}
\toprule
Parameter & -2 ($\sigma$)& -1 ($\sigma$)& +1 ($\sigma$)& +2 ($\sigma$)\\
\midrule
NICER PL Flux& 1.78 & 0.61 & 1.93 & 1.69 \\
NICER PL $\Gamma$& 0.01 & -1.42 & -1.76 & -0.72 \\
NICER DBB Flux& 5.13 & 2.34 & 3.54 & 0.26 \\
NICER DBB $\Gamma$& -0.30 & -1.73 & -1.46 & 0.60 \\
NICER DBB kT& -0.61 & 0.76 & -0.85 & 1.98 \\
NICER DBB Norm& 1.33 & $\infty$& $\infty$& 1.33 \\
Swift Flux & 1.65 & 1.86 & 0.24 & 0.27 \\
Swift $\Gamma$& -0.16 & -1.06 & -0.30 & 0.05 \\
\bottomrule
\end{tabular}
\label{Glitch2}
\end{table}

\begin{table}
\centering
\caption{Residuals (in units of $\sigma$) from simple linear fit for Glitch 3 (MJD 58333.500).}
\begin{tabular}{lcccc}
\toprule
Parameter & -2 ($\sigma$)& -1 ($\sigma$)& +1 ($\sigma$)& +2 ($\sigma$)\\
\midrule
NICER PL Flux& -4.64 & -1.75 & -0.69 & -3.28 \\
NICER PL $\Gamma$& 4.45 & -0.78 & 0.87 & 1.73 \\
NICER DBB Flux& -4.06 & -0.31 & 0.58 & -0.87 \\
NICER DBB $\Gamma$& 2.58 & -0.44 & 0.94 & 1.32 \\
NICER DBB kT& 1.87 & 0.44 & -0.52 & -0.19 \\
NICER DBB Norm& 2.42 & 1.58 & 0.98 & 1.26 \\
Swift Flux & -1.06 & -0.05 & -0.38 & N/A\\
Swift $\Gamma$& 0.19 & 0.27 & -1.06 & N/A\\
\bottomrule
\end{tabular}
\label{Glitch3}
\end{table}

In addition to a long-term change in spectral evolution caused by glitches, one might expect to see some transient change in the observed spectrum around the time of a glitch. Unfortunately, due to the fact that the observations are unevenly sampled time series data with relatively high uncertainties, it is difficult to statistically test for such an effect. However, in Tables \ref{Glitch1}-\ref{Glitch3}, we have provided the standard deviations from a linear fit to the Swift data and both NICER models of the two points before and after each glitch. While there are some large deviations from the trendline, especially around the 3rd glitch, it is important to note that there is no consistent trend in the behavior of any of the parameters before or after glitches, excluding the possibility that glitches consistently create a transient increase or decrease in any parameter. However, we cannot exclude the possibility of more complex effects of glitches on the ULXP system, such as the creation of short-term oscillations that could be detected in the spectra. Such transient changes, if they were to happen, could also have lasted just minutes or hours, not long enough to be detected in the NICER observations at all, and so we cannot exclude this possibility either. The entries with \(\infty\) correspond to observations where the calculated diskbb parameter error bar was extremely low, resulting in extremely high relative residuals that can be ignored, and the entries with N/A are due to the fact that there was only a single Swift observation after the third glitch.
\subsection{Changes in the NICER Data Coincident with the Third Glitch}
One of the most notable features of both fits to the NICER data is the rapid decrease in best fit flux immediately prior to the third glitch at MJD 58333.5. The glitch is also followed by an apparently sharp increase in photon index, corresponding to a sudden softening of the spectrum.
\\\\
One possibility that we considered, given the sharp decline in flux, is that the third ``glitch" (the identification of which was described by \cite{2019ApJ...879..130R} as ``somewhat less secure" due to a gap in observations and generally lower cadence around the proposed glitch epoch) was caused by a transient drop in the accretion rate rather than an actual pulsar glitch. Given that, for ULXPs, \(\dot\nu\propto\dot M\propto L\), where \(\dot \nu\) is the time derivative of the spin frequency, \(\dot M\) is the accretion rate, and \(L\) is the luminosity (this is not true for all accreting neutron stars, which typically have a scaling power \(< 1\), but it is true for the radiation-pressure-dominated (RPD) disks of ultraluminous systems, \cite{2019A&A...626A..18C}), the decrease in flux by approximately a factor of 2 in the \(\sim5\) days (corresponding to a \(\sim\)5 day lapse in well-timed data points in Fig. 5 in \cite{2019ApJ...879..130R} around the glitch epoch of 58333.5) prior to the third glitch could have caused a reduction in spin-up rate if this was due to a lapse in accretion. If the accretion rate were reduced by a factor of 2 for this period, the total resulting decrease in spin-up would be \(9\times10^{-5}\ \mathrm{Hz}\), more than enough to account for the observed glitch of measured \(\Delta\nu=3.7(5)\times10^{-5}\ \mathrm{Hz}\). However, the accretion rate would have had to return to close to its previous value shortly after this to explain the continued spin-up observed, even as the flux remained low from obscuration, as shown in Figs. \ref{NICERSimple} and \ref{NICERComplex}. Additionally, variations in the flux of ULX-1 cannot be treated as a reliable measure of variations in accretion rate, given that \cite{2019MNRAS.488.5225V} demonstrated a nearly complete decoupling between observed flux and accretion rate. This fact, along with a lack of well-defined physical mechanisms for a transient decrease in accretion such as this, makes this scenario unlikely. However, a transient decrease in accretion rate closely followed by an increase in obscuration around the third glitch does match the data reasonably well, as the photon index (assumed to correspond to obscuration) seems to increase immediately following this glitch.
\\\\
Another possible explanation for the behavior is that the glitch caused the observed spectral changes. While it cannot easily explain the decrease in flux which took place prior to the glitch, the glitch itself corresponded to a change in rotational energy of \(E_{\mathrm{glitch}}=4\pi^2I\nu\Delta\nu\) \citep{PhysRevD.101.103009}, which, using the canonical value of \(I=10^{45}\ \mathrm{g}\ \mathrm{cm}^2\), gives a glitch energy of \(10^{40}\ \mathrm{erg}\). One could imagine this energy, if fully or partially expelled into the disk, creating an increased outflow responsible for increased obscuration. However, \(10^{40}\ \mathrm{erg}\) is less than 100 seconds of the total luminosity of the system, so it is unclear if an injection of this amount of energy could create a significant effect on the disk lasting several days or longer, which would be required for the glitch to cause the observed increase in photon index.
\\\\
Therefore, we conclude that it is probable that the correspondence between the third glitch and the spectral changes is coincidence. Given that glitches are well established to be a process internal to the neutron star, and, as discussed above, that a temporary reduction in accretion is an unlikely cause, this seems to be the most likely explanation for the observed spectral behavior. 
\subsection{Cause of the Decline in Flux \label{fluxdecline}}
\begin{figure}
    \centering
    \includegraphics[width=0.9\linewidth]{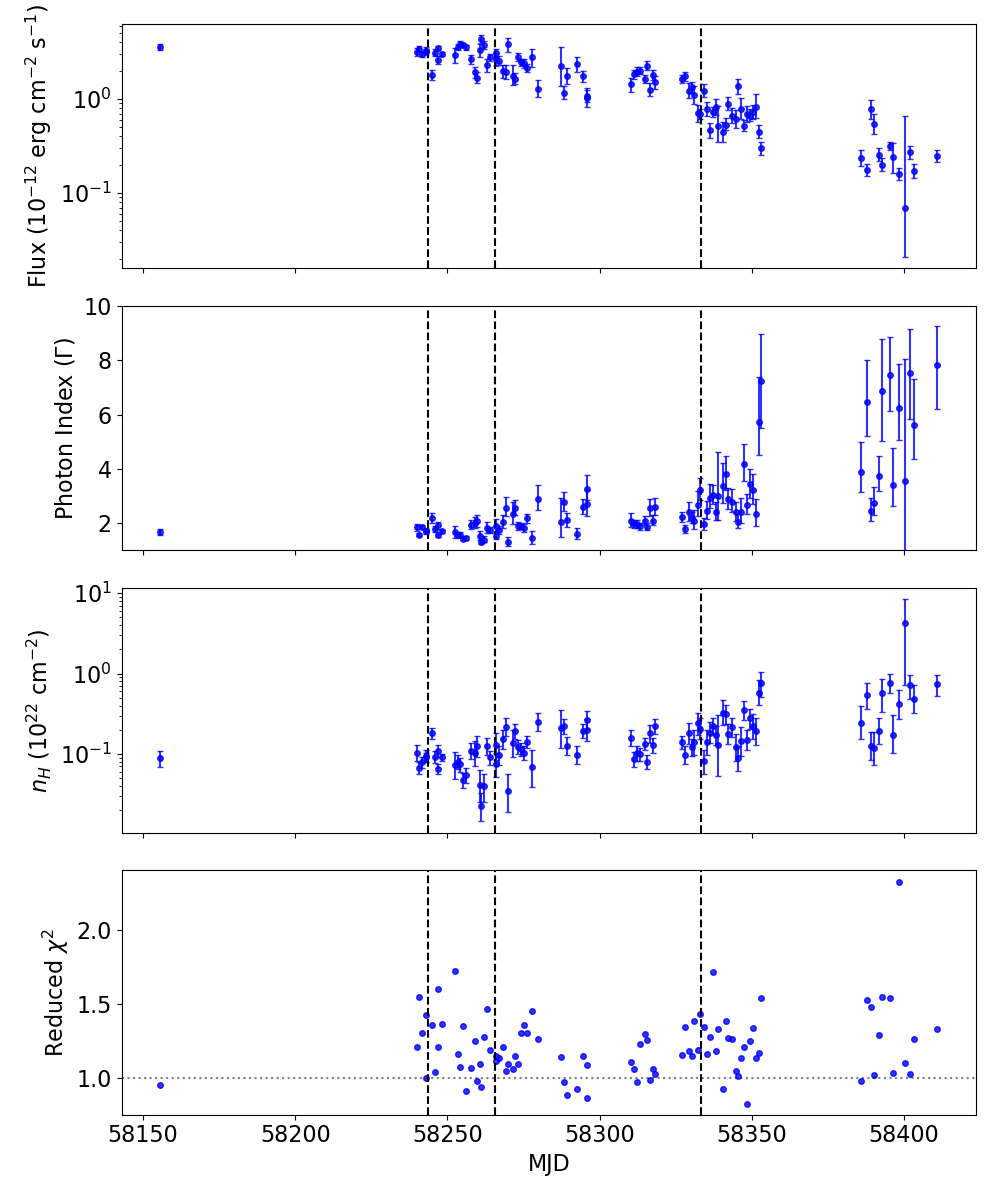}
    \cprotect\caption{Plot of the best fit flux, photon index, column density, and reduced chi-squared (equal to \(\chi^2/ \mathrm{DOF} \)) for a \verb|tbabs(powerlaw)| model and \texttt{SCORPEON} background fitted to the NICER data by MCMC, with the inclusion of a model spectrum of the contaminant NGC 300 X-1. The vertical dashed lines indicate the glitch epochs reported by \cite{2019ApJ...879..130R}. The plot shows the same decrease in flux, an even larger increase in \(\Gamma\) over time, and an increase in \(n_H\) by approximately an order of magnitude over the course of the observations. The value of \(\chi^2/ \mathrm{DOF}\) is similar to the absorbed powerlaw model with \(n_H\) fixed at 0.11 over most observations, and is slightly closer to 1 when averaged across all observations.}
    \label{NICERUnfrozen}
\end{figure}
\begin{figure}
    \centering
    \includegraphics[width=0.9\linewidth]{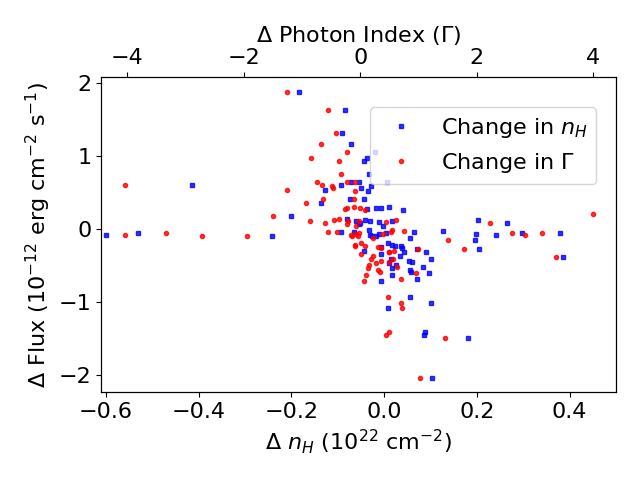}
    \cprotect\caption{Plot of the change in flux vs. the change in photon index (red circles) and the change in column density (blue squares) from one observation to the next in the fits to the NICER data. The plot shows a clear inverse relationship between flux and both photon index and column density. In addition, the correlation with photon index is slightly tighter than with column density.} 
    \label{DeltaGammanH}
\end{figure}
It is immediately apparent from the plots of ULX-1's spectral characteristics over time in Figs. \ref{NICERSimple}-\ref{NICERSwiftCompareResiduals} that the observed decline in flux was not smooth nor even monotonic, with significant observed short-term variability in all spectral parameters. In principle, this could be caused by poor fits to the spectral data, but as we will show, this variability is at least in part physical. 
\\\\
To test the mechanisms proposed by \cite{2019MNRAS.488.5225V} for the dimming of the source, which involve absorption by some form of obscuring material, we reran the fit for the absorbed powerlaw model of the NICER data with the \(n_H\) parameter left free rather than fixed at 0.11. The resulting best fit parameters are plotted versus time in Fig. \ref{NICERUnfrozen}. The mean reduced chi-squared value is 1.21, compared to 1.23 for the model with \(n_H\) fixed, indicating no significant improvement of the fit with \(n_H\) left free. Interestingly, the figure shows that the best fit \(\Gamma\) increased along with \(n_H\), rather than the increase in \(n_H\) substituting for increased \(\Gamma\) as one might expect. In fact, the increase in \(\Gamma\) over time for the model with \(n_H\) free is faster than the increase over time with \(n_H\) fixed (though this is still significant). Physically, this indicates that as the spectrum dimmed, it softened on average but retained some of its harder component. This is inconsistent with both of the simplest possible explanations for the dimming. For a decrease in accretion rate (which is also excluded from consideration given the lack of change in spin-up described by \cite{2019MNRAS.488.5225V}), one would expect a softening of the spectrum with no significant change in \(n_H\). For an increase in gas obscuring the source, with no other change in the system, one would expect to see an increase in \(n_H\) combined with a \textit{decrease} in \(\Gamma\), as the obscuring material would preferentially absorb softer X-rays. \cite{2022ApJ...940..138N} also find this same spectral softening in their analysis. They propose that this effect could be caused by absorption and reemission at lower energies of hard X-rays from the central emission region by matter in the disk. Our results qualitatively agree with this conclusion, but more complex explanations are possible, for example a change in the geometry of the accretion system affecting the fraction of photons that are Comptonized, or the fraction of these photons that are beamed in the direction of Earth.
\\\\
The results of fitting the powerlaw + disk blackbody model, plotted in Fig. \ref{NICERComplex}, also provide insight into the source of the dimming. While these fits are the worst of all the models, and the disk components in particular have high error bars, there are still clear global trends in the data that are significant enough to draw conclusions from. In this model, the disk component accounts for the soft blackbody photons emitted from a disk with a temperature gradient, while the powerlaw component stands in for the Comptonized and very hot thermal photons emitted by the central region of the system, including the accretion column. Therefore, the fact that this model exhibits an increase in photon index similar to the other fits to the NICER data lends further evidence to the idea that the photons from the central emission region were somehow softened. Furthermore, the best fit disk temperature stayed steady over time, while the apparent disk radius increased (and therefore the fraction of the light coming from the disk increased as well). This behavior agrees with the picture proposed by \cite{2019MNRAS.488.5225V} of a precessing warped accretion disk which moves to obscure the central emission region responsible for the majority of the luminosity, and especially the majority of the hard X-ray photons. Furthermore, while it may seem non-physical, the increase in apparent disk radius could be caused by a reorientation of part or all of the disk relative to the observer. If the disk moved from a more edge-on orientation to a more face-on orientation, the apparent radius would increase. Alternatively, for a mostly edge-on disk, warping perpendicular to the plane of the disk would also increase the apparent disk area. 
\\\\
We also plot the change in the best fit flux relative to the first observation as a function of the change in the best column density and photon index in Fig. \ref{DeltaGammanH}. Changes in flux are significantly negatively correlated with changes in both \(n_H\) and \(\Gamma\). First, this indicates that the observed short-term variations in the flux are not exclusively a product of systematic errors or poor fitting, but are instead at least partly physical and correlated with other spectral changes in the system. Second, the changes in flux are slightly more tightly correlated with changes in \(\Gamma\) than with changes in \(n_H\), which is both visible in the figure and statistically measurable given that the correlation coefficient (excluding outliers) \(r=-0.36\) between flux and \(n_H\) whereas \(r=-0.39\) between flux and \(\Gamma\). Once again, this is the opposite of what one would expect for dimming caused by obscuration of the central emission region by gas. Finally, these short term variations in spectral parameters cannot be fully explained by any variable activity in the contaminating source X-1, as the amplitude of the variations in flux in the NICER data are larger than both the total reported average flux for X-1 and a spectrally-calculated flux for X-1 using any of the Swift observations. Therefore, the emerging picture of ULX-1's rapid decline in flux is one which is complex and not easily explained by a single known mechanism.
\subsection{Secondary Periodicity in the Data}
\begin{figure}
    \centering
    \includegraphics[width=0.9\linewidth]{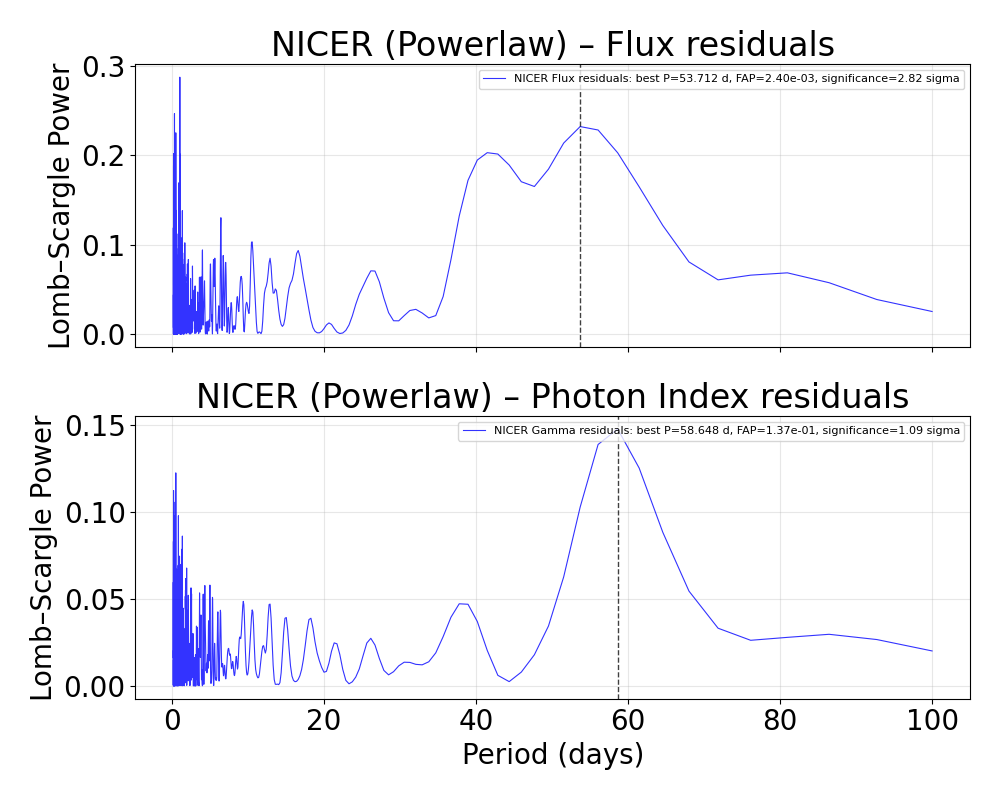}
    \cprotect\caption{Lomb-Scargle periodogram of the residuals to a linear fit of the NICER spectral data with the absorbed powerlaw model. Excluding aliasing, the most prominent features are a preferred period around 50 days in the flux, and a period around 60 days in the photon index. The best period (outside of short-period aliasing) and its false alarm probability and statistical significance are listed in the legend.} 
    \label{NICERSimpleResidualPeriodogram}
\end{figure}
\begin{figure}
    \centering
    \includegraphics[width=0.9\linewidth]{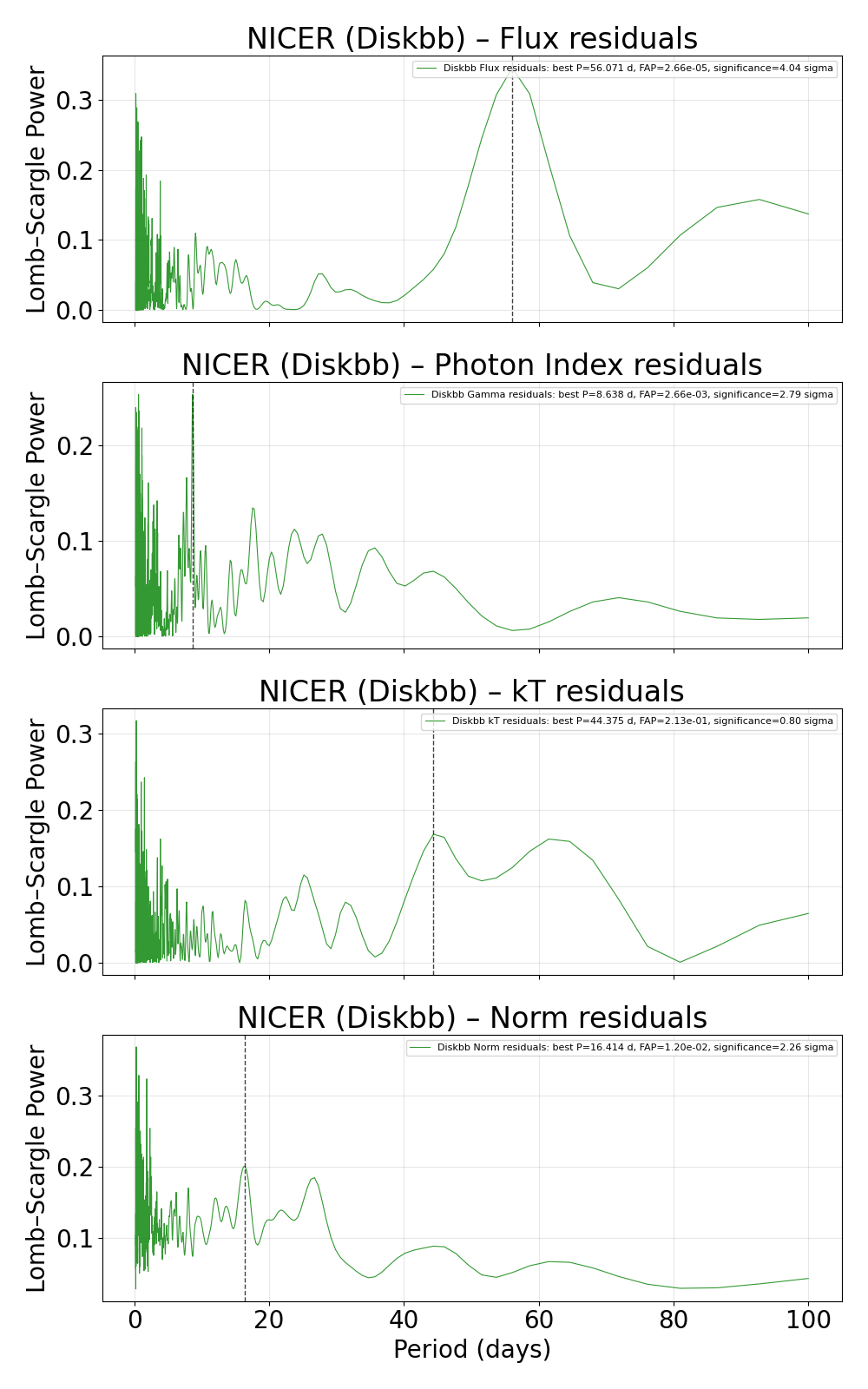}
    \cprotect\caption{Lomb-Scargle periodogram of the residuals to a linear fit of the NICER spectral data with the absorbed powerlaw+disk blackbody model. Excluding aliasing, the most prominent features are a preferred period around 50-60 days in the flux, and a period around 45 days in the disk temperature. The best period (outside of short-period aliasing) and its false alarm probability and statistical significance are listed in the legend.} 
    \label{NICERComplexResidualPeriodogram}
\end{figure}
\begin{figure}
    \centering
    \includegraphics[width=0.9\linewidth]{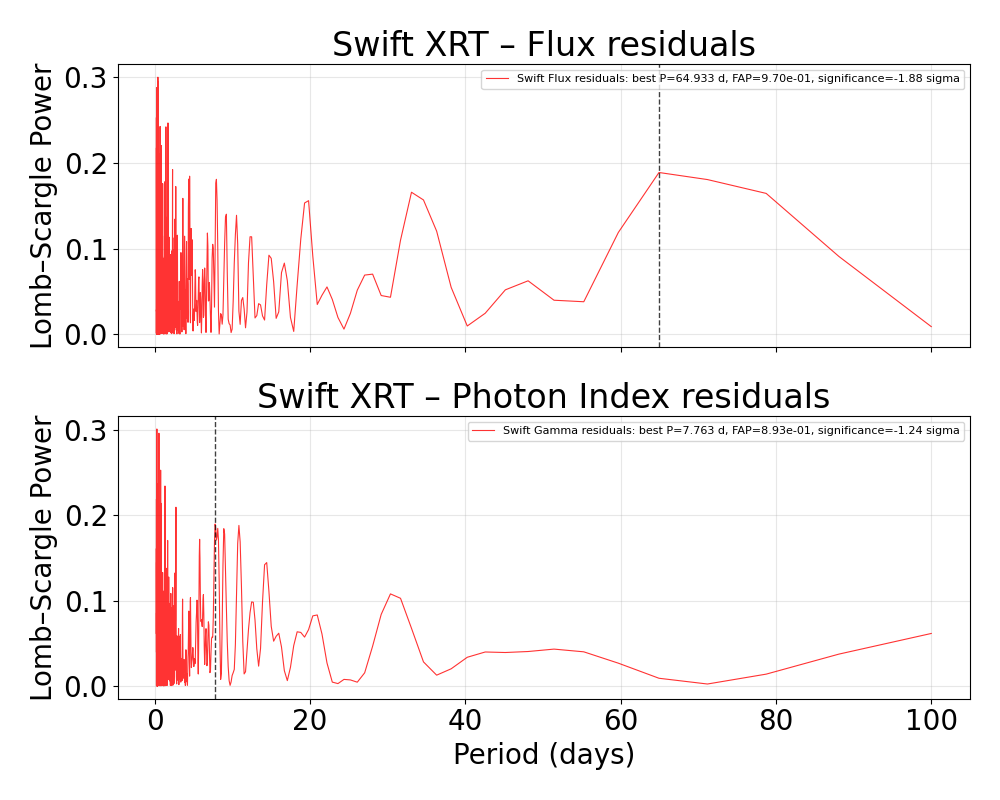}
    \cprotect\caption{Lomb-Scargle periodogram of the residuals to a linear fit of the Swift spectral data. Excluding aliasing, the most prominent feature is a preferred period around 60 days in the flux. The best period (outside of short-period aliasing) and its false alarm probability and statistical significance are listed in the legend.} 
    \label{SwiftResidualPeriodogram}
\end{figure}
\begin{figure}
    \centering
    \includegraphics[width=0.9\linewidth]{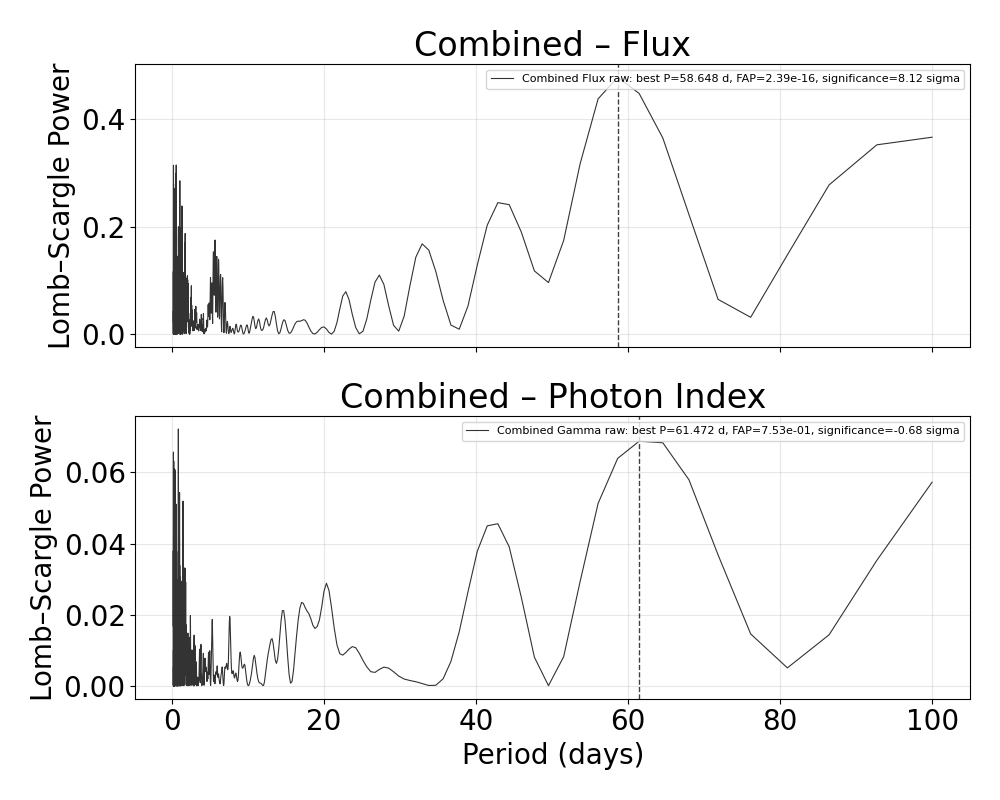}
    \cprotect\caption{Lomb-Scargle periodogram of the raw, combined NICER and Swift spectral data with an absorbed powerlaw model. The plot is mostly dominated by aliasing and long periods around 60 days caused by the overall decline in flux and the length of data collection. Because of the larger number of observations and lower error bars of the NICER data, the NICER data dominates the fit, and the periodogram closely resembles the periodogram of just the NICER data with the absorbed powerlaw model. The best period (outside of short-period aliasing) and its false alarm probability and statistical significance are listed in the legend.} 
    \label{CombinedPeriodogram}
\end{figure}
\begin{figure}
    \centering
    \includegraphics[width=0.9\linewidth]{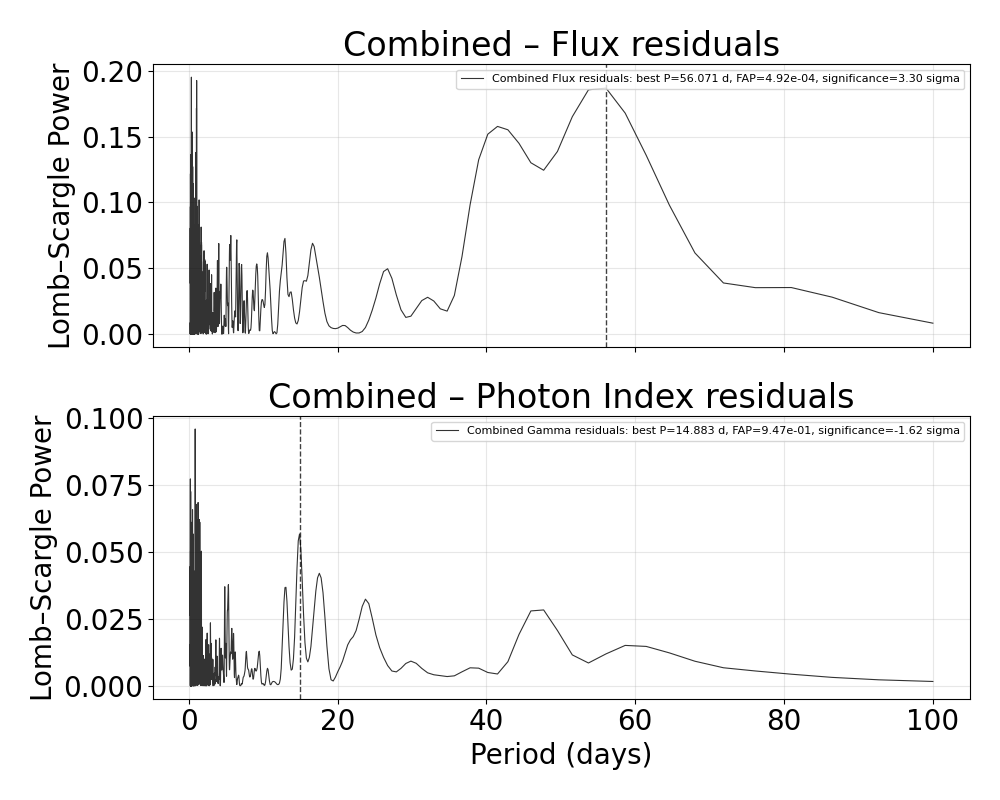}
    \cprotect\caption{Lomb-Scargle periodogram of the residuals to a linear fit of the combined NICER and Swift spectral data, with an absorbed powerlaw model. Excluding aliasing, the plot shows a preferred period in the flux of \(\sim60\) days.  Because of the larger number of observations and lower error bars of the NICER data, the NICER data dominates the fit, and the periodogram closely resembles the periodogram of just the NICER data with the absorbed powerlaw model. The best period (outside of short-period aliasing) and its false alarm probability and statistical significance are listed in the legend.} 
    \label{CombinedResidualPeriodogram}
\end{figure}

Finally, we performed an error-weighted Lomb-Scargle (LS) analysis of both the raw data and residuals of all three spectral models on the NICER-only, Swift-only, and combined NICER-Swift set to search for any additional periodicity (beyond the overall dimming) in the source. The periodograms with significant features are shown in Figs. \ref{NICERSimpleResidualPeriodogram}-\ref{CombinedResidualPeriodogram}. The legends of the plots include the best period (constrained to be greater than 5 days to exclude short-period aliasing) and its false alarm probability (FAP) and statistical significance. The most prominent feature in the LS analyses, visible in all of the periodograms of the flux residuals using the NICER data as well as the periodogram of the combined (Swift+NICER) raw flux, is a spike in the LS power at a period of \(\sim\)50-60 days. This spike has significance \(\sim3\sigma\) or more in all of the flux periodograms, and a low \(1\sigma\) significance at the same period in the photon index for the simple powerlaw model, overall suggesting some evidence of a periodicity in the data. That being said, the fact that the period is nearly 1/3rd of the length of the epoch with high-cadence NICER observations, and the fact that the best period changes to 40-50 days across all of the periodograms when they are not error-weighted causes us to consider this periodicity to be tentative and in need of further evidence. Nonetheless, the presence of this periodicity across fits and in both the raw data and residuals compels us to analyze it further, and take the opportunity to consider possible sources of periodicity in ULXPs. 
\\\\
As discussed in Section \ref{fluxdecline}, various forms of precession have been proposed as the causes of periodic oscillations in flux in ULXP systems. Lense-Thirring precession was proposed to be the cause of the longer-period (of order \(\sim300\) days, or double the time it took to decline in 2018, though it is unclear if it is oscillatory), higher-amplitude flux variation in NGC 300 ULX-1 by \cite{Vasilopoulos2019}, but could instead be the cause of this 60-day period variation as well. \cite{2019MNRAS.489..282M} give an expression for the period of Lense-Thirring precession of the optically thick envelope, composed of outflows from the disk which could partially obscure it and reduce the flux from the source:
\[P_{\mathrm{prec}}=\frac{GM\pi}{3c^3a_*}r_\mathrm{sph}^3\left[\frac{1-(\frac{r_{\mathrm{in}}}{r_{\mathrm{sph}}})^3}{\mathrm{ln}(\frac{r_{\mathrm{sph}}}{r_{\mathrm{in}}})}\right]\times\left(\frac{r_{\mathrm{out}}}{r_{\mathrm{sph}}}\right),\]
where \(r_{\mathrm{sph}}\) is the spherization radius, \(r_{\mathrm{in}}\) is the radius of the inner edge of the disk, and \(r_{\mathrm{out}}\) is the 'photospheric' radius at which the outflows become optically thin, and \(a_*\) is the dimensionless spin of the neutron star, equal to \(\frac{2\pi I c}{P_{\rm{spin}}GM^2}\). Using ULX-1's spin period of \(\sim18\) s and the canonical neutron star moment of inertia \(I\) of \(10^{45}\) g \(\mathrm{cm^2}\) and mass \(M\) of \(1.4\ M_\odot\), we obtain \(a_*=2\times10^{-5}\). Given this value and using the same assumptions as \cite{2019MNRAS.489..282M} for reasonable values of the characteristic radii (\(r_\mathrm{sph}\approx300\ R_G\), \(r_\mathrm{out}\approx2000\ R_G\), and \(r_\mathrm{in}\approx100\  R_G\), where \(R_G=\frac{GM}{c^2}\approx2\ \mathrm{km}\) is the characteristic gravitational radius), one obtains a precession period of \(\sim660\) days. Consulting Tab. 2 and the equations for these radii from \cite{2019MNRAS.489..282M}, we can determine that it would therefore be possible to have a combination of values for these radii that would produce a 60-day period, but, particularly due to ULX-1's long spin period and high accretion rate, this would likely require a low magnetic field (\(\sim10^{10}\ \rm{G}\) or less), possibly combined with a high mass of the central neutron star (nearing \(2\ \rm{M_\odot}\)). This requirement for a low magnetic field in particular is inconsistent with previous derivations of ULX-1's magnetic field as summarized in \cite{Pan2022}, which were \(\sim10^{12}\ \rm{G}\) at the lowest. We discuss \cite{Pan2022} and derivations of ULX-1's magnetic field further in the context of free precession below.
\\\\
Free precession of the central NS and/or disk has also been proposed as a possible source of flux variation with similar periods to this possible variation in ULX-1, including a 39 d super-orbital period in M51 ULX-7 \citep{Vasilopoulos2020}. This precession could generate a variation in flux by causing a warped disk to obscure the central NS or by changing the direction of outflows which could also block light from the NS. The period of such a precession is given by
\[P_\mathrm{prec}=\frac{P_\mathrm{spin}}{\epsilon \cos \chi},\]
where \(\epsilon\) is the NS ellipticity, and \(\chi\) is the angle between the axis of rotation and the axis of inertial asymmetry. Due to the relatively long period of the central NS in ULX-1 of \(\sim 18\ \mathrm{s}\), the implied ellipticity and angle for the \(\sim40\) day period in the LS periodograms is \(\epsilon \cos \chi \approx 4\times10^{-6}\), giving an ellipticity of order \(10^{-5}\) or less for most plausible angles (\(\lesssim85 \degree\), or anything other than a very nearly equatorial ellipticity). This ellipticity is larger than any observed or implied by similar periodic phenomena in other neutron stars, and is at the high end of the limits placed on the maximum stable pure NS ellipticity by both theoretical work and continuous wave searches \citep{Johnson_McDaniel_2013, 2025ApJ...983...99A}. Therefore, it is possible that this ellipticity is \textit{above} the stable limit that can be held by the crust on its own, making free precession a less likely underlying mechanism. 
\\\\
One common proposed cause of ellipticity in neutron stars is the shaping of the star by its own magnetic field. Using a simple formula from \cite{2008MNRAS.385..531H}, we can express this ellipticity as a function of the magnetic field strength of the star assuming a purely poloidal field:
\(\epsilon\approx8\times10^{-11}\left(\frac{R}{\rm{10\ km}}\right)^4\left(\frac{M}{1.4M_\odot}\right)^{-2}\left(\frac{\overbar{B}}{10^{12}\ \mathrm{G}}\right)^2\), 
where \(\overbar{B}=0.54B_s\) is the volume-averaged magnetic field (and where \(B_s\) is the surface magnetic field) and \(\epsilon\) is the ellipticity generated by this field. For an ellipticity of \(10^{-5}\), and again assuming the canonical neutron star properties of \(R=10\ \rm{km}\) and \(M=1.4M_\odot\), the implied surface magnetic field \(B_s\) would be \(\sim 7 \times 10^{14}\ \mathrm{G}\), high among ULXPs\footnote{In fact, \(7 \times 10^{14}\) G would mark ULX-1 as a magnetar. It is still an open question in the study of ULXPs whether they are powered by magnetars, more typical neutron stars with B-fields of order \(10^{12}\) G, or both \citep{2023NewAR..9601672K}}. In addition, as discussed in \cite{2008MNRAS.385..531H}, the ellipticities provided by this expression are likely large, given that the neutron star magnetic field likely has a combination of poloidal and toroidal (which has an order-of-magnitude weaker contribution to ellipticity) components, and that this expression is heavily dependent on the neutron star equation of state, meaning that the real magnetic field required for \(\epsilon=10^{-5}\) is likely \(\ge10^{15}\ \rm{G}\). Furthermore, derivations of ULX-1's magnetic field strength have produced different estimates using different methods, ranging as low as \(\sim10^{12}\ \mathrm{G}\) based on the accretion torque, but an estimate of the magnetic field based on the accretion rate of the pulsar by \cite{Pan2022} put the strength \(3 \times 10^{14}\ \mathrm{G}\), suggesting that such a high B-field for the source is possible. It is also worth noting that a magnetic field strength of \(\sim10^{14}\ \mathrm{G} \) rules out the type of flux variation caused by Lense-Thirring precession described by \cite{2019MNRAS.488.5225V} as for such a B-field the magnetospheric radius is larger than the photospheric radius, preventing the formation of an envelope thick enough to block light from the source \citep{2019MNRAS.489..282M}. This result for the magnetic field, as well as the independently derived similar result in \cite{Pan2022}, therefore would call into question the model proposed in \cite{2019MNRAS.488.5225V} involving precession or other variability in an optically thick envelope.
\\\\
Finally, both radiation pressure and magnetosphere torque have been proposed as possible causes of warping, precession, and other oscillations in accretion disks (\cite{1996MNRAS.281..357P} and \cite{2000nsf....9986740L}). However, there has not been much work in the past two decades describing these mechanisms, and hence they have not been modeled for the case of ULXPs, which have atypical amounts of radiation pressure and likely atypical magnetospheres among accreting neutron stars. Therefore, it is not productive to numerically evaluate whether these mechanisms could produce an oscillation of the appropriate period.
\section{Discussion\label{discussion}}
\subsection{Other Studies on NGC 300 ULX-1}
Overall, this work finds no major contradiction to the three papers whose methods we sought to improve upon, namely \cite{2019ApJ...879..130R},  \cite{2019MNRAS.488.5225V}, and \cite{2022ApJ...940..138N}. While we use more robust spectral analysis methods than these previous works, and achieve better fits to the spectral data, particularly late in the observing campaign, we do not find evidence for any consistent effect on the observed spectrum by glitches. This result is consistent with expectations from the exchange of angular momentum with superfluid vortices in the neutron star, which is the currently favored mechanism for glitches. However, we do find a sharp decrease in flux from the source immediately before the third glitch candidate proposed by Ray et al., which we argue makes this candidate a possible, though unlikely, false detection. \cite{2019MNRAS.488.5225V} and \cite{2022ApJ...940..138N} focus on the decline in flux, arguing in favor of the Lense-Thirring precession of a warped disk initially proposed by Vasilopoulos, and one which is absorbing and reemitting light from the central region as proposed by \cite{2022ApJ...940..138N}. Our results agree with these conclusions, but we find some evidence of further complexity or processes unaccounted for in this picture.
\\\\
Several studies of ULX-1 have taken place in recent years over a variety of wavelengths. Most of this monitoring is summarized in \cite{2025ApJ...983...53C}. They detect the optical counterpart to the X-ray source, which they document using observations from 2024 as having dimmed by \(>2.5\) mag in the \(r'\) band compared to its optical luminosity in 2017, when it was spectrally classified as an red supergiant. In addition, they review the results of Swift X-ray monitoring of ULX-1 since 2018, which show that the source continued to dim after the NICER observing campaign and has not significantly brightened since, with Swift observations only able to place upper limits on the X-ray flux. They argue that this indicates that the neutron star's accretion rate has become sub-critical, though accretion continued at least through 2020. It is worth noting that the analysis of these 2020 observations with Chandra was unable to perform timing of the X-ray pulsar. This means that, given the decoupling of flux and the underlying spin-up and therefore accretion rates for this source observed by \cite{2019MNRAS.488.5225V}, it seems possible, though maybe not probable, that accretion continued past 2020, even at a super-Eddington rate, and that extreme levels of absorption are responsible for the dimming. \cite{2025ApJ...983...53C} also propose that the optical dimming of the companion star was caused by a ``failed supernova" in the companion, which they claim ultimately collapsed into a black hole after ejecting some of its atmosphere. They therefore propose that the remaining X-ray and optical light observed from the system in 2020 and 2024 was powered by residual accretion. We argue that this proposed mechanism, while it accounts for the dimming of both counterparts, does not match the source's evolution during the NICER campaign, where the accretion rate remained constant while the source dimmed. This suggests that at least during 2018, the dimming was caused by obscuration rather than a fundamental decrease in accretion rate. While the failed supernova could have occurred after this period, it would not explain the dimming in the observations from 2018 that we analyze.
\\\\
Recently, \cite{2026arXiv260413711B} used JWST data taken in late 2024 to confirm the existence of a surviving infrared counterpart with \(\log(L/L_\odot)=4.11\pm0.02 \). The authors argue that this evidence rules out the possibility of a failed supernova, which would have eliminated detectable infrared emission from the system. In analyzing the spectra, they also find strong evidence for absorption by a large amount of dust in the stellar system, particularly silicon carbide. While the increased presence of this dust could explain some of the dimming during 2018 due to absorption, as well as some of the absorption features in individual spectra, including an absorption feature at \(\sim1.8\ \mathrm{keV}\) consistent with the silicon K-edge\footnote{\href{https://physics.nist.gov/PhysRefData/XrayMassCoef/ElemTab/z14.html}{https://physics.nist.gov/PhysRefData/XrayMassCoef /ElemTab/z14.html}}, this dust could not be responsible for the lack of observed X-ray light from the system since 2020, especially given the continued presence of visible infrared and optical counterparts. Therefore, it is likely that accretion onto the neutron star has significantly slowed or stopped entirely, at least temporarily around 2020. 
\subsection{Relevance for the Study of Ultraluminous X-ray Pulsars}
NGC 300 ULX-1 is relatively unique among ULXPs as the only known ULXP confirmed to be accreting from a red supergiant and the only known ULXP to have undergone spin-down glitches. On the one hand, this limits the applicability of these results to ULXPs as a class, which have been found to be relatively diverse with a variety of companion stars (including A- and O-type supergiants, Be stars, and other possible red supergiant detections) and environments \citep{2023NewAR..9601672K}. This diversity suggests that super-Eddington accretion can be sustained across a wide variety of binary configurations, complicating efforts to build a unified picture of the class from any single source, and especially one with such unique behavior as ULX-1. 
\\\\
On the other hand, the unique aspects of ULX-1 provide an interesting opportunity to analyze and revise models of super-Eddington accretion. The decline in observed flux by a factor of 50 during 2018, which is the most dramatic sustained flux variation observed in any known ULXP over a comparable timescale, and the apparent decoupling of this flux decline from the underlying accretion rate are important pieces of evidence in determining geometry and dynamics of the accretion system \citep{2023NewAR..9601672K,2019MNRAS.488.5225V}. Any complete model of ULX-1's variability must account for an obscuring mechanism that can reduce the observed X-ray luminosity by nearly two orders of magnitude while leaving the accretion torque on the neutron star essentially unchanged. Such a model must also account for the observed spectral softening and possible increase in apparent disk radius found by this work. This future model of the specific behavior of ULX-1 could, in turn, be used to meaningfully constrain general theoretical models of outflows, disk precession, and radiation transfer in super-Eddington systems. 
\\\\
Finally, the potential confirmation of the nearly magnetar-level magnetic field strength of \(\sim10^{14}\ \mathrm{G}\) found by \cite{Pan2022} by this work would also provide a significant constraint on models of super-Eddington accretion. In particular, such a magnetic field strength, which has not yet been confirmed in any other ULXP, would support models of super-Eddington accretion that propose that the unique anisotropic accretion geometry (including a larger inner disk radius and stronger accretion column) and  the reduction of the electron scattering cross-section made possible by a magnetic field of this strength are what allow the neutron star to accrete at such a high rate \citep{2015MNRAS.454.2539M}. Therefore, this work provides some indication that further development of super-Eddington accretion with magnetar-level field strengths is warranted.
\section{Conclusion}
In summary, we performed the most robust analysis to date of the 2018 NICER observations of NGC 300 ULX-1 by using the \texttt{SCORPEON} background model and including a model of the contaminant source NGC 300 X-1. In addition, we analyzed Swift XRT observations from the same period, providing an independent check on the validity of the NICER results. These methodological improvements allowed us to more precisely characterize the spectral evolution of the source, especially during the later stages of the observing campaign when the dimming of the source negatively impacted the precision of the spectral modeling of prior work.
\\\\
We find evidence for spectral evolution that both confirms and extends the results of previous studies. We confirm that the source underwent a decline in flux exceeding an order of magnitude over the course of the 2018 campaign, and that this decline was accompanied by a significant softening of the X-ray spectrum, reflected in the increasing photon index seen in both the absorbed powerlaw and absorbed powerlaw plus disk blackbody models fitted to the NICER data. Most interestingly, this softening persists even when the column density is left free to vary, with both \(n_H\) and \(\Gamma\) rising together. This co-evolution of the spectral parameters is inconsistent with simple models of dimming caused by either a decrease in the accretion rate or a straightforward increase in line-of-sight gas absorption, and instead points toward a more complex change in the geometry of the accretion system, possibly involving a change in the fraction of photons that are Comptonized, the degree to which photons from different components of the system are beamed toward Earth, or absorption and reemission of hard photons by the disk. 
\\\\
The evolution of spectral parameters of the two-component powerlaw+disk blackbody model provided further evidence about the cause of the dimming. While the disk parameters themselves are poorly constrained and carry large uncertainties, the overall trends are clear: the inner disk temperature remained approximately constant over the course of the campaign while the apparent inner disk radius increased. This behavior is consistent with the precessing warped disk scenario proposed by \cite{2019MNRAS.488.5225V}, in which the optically thick disk gradually moves to occult the hard-X-ray-emitting central region while the softer disk emission remains relatively unobscured. A reorientation of the disk relative to the observer, specifically a shift from a more edge-on to a more face-on geometry, could also contribute to the apparent increase in disk radius. Our results therefore provide qualitative support for the precession model, while also indicating that the spectral evolution is more complex than can be explained by only this or any other simple mechanism for the dimming. Finally, we also argued that the failed supernova explanation proposed by \cite{2025ApJ...983...53C} fails to explain the variability during 2018, though it may do so for the further dimming of the source after this period.
\\\\
We also found no statistically compelling evidence that any of the three spin-down glitches detected by \cite{2019ApJ...879..130R} had a consistent or long-lasting impact on the observed spectrum. The preference for piecewise over global linear fits to the NICER data around the glitch epochs almost certainly reflects the general non-smoothness of the spectral evolution rather than any glitch-driven change. In addition, neither the best fit parameters of the piecewise fits nor the standard deviations from a global linear fit of the observations immediately before and after the glitches reveal any consistent effect on any spectral parameter. This result is consistent with the superfluid-driven mechanism for glitches, which involves an exchange of angular momentum entirely internal to the neutron star and predicts no direct effect on the X-ray emitting regions. We cannot, however, fully exclude more subtle effects, such as short-lived transient changes in the spectrum at the time of glitches that would be undetectable given the cadence and sensitivity of the NICER observations. 
\\\\
In addition, we analyzed the unusual spectral evolution around the time of the third glitch, involving a decline in flux immediately prior to the glitch and an increase in photon index immediately after. We evaluated the possibility of a transient dip in accretion rate (and therefore a false detection of the glitch) or of the injection of glitch energy into the disk being responsible for this behavior. However, we concluded that the most likely explanation is coincidence.
\\\\
Finally, we performed a Lomb-Scargle analysis and found very weak evidence for a secondary periodicity of \(\sim60\ \mathrm{d}\) in the data, present across both spectral models for the NICER data, the Swift data, and the combined data set. While we cannot definitively identify the physical origin of this periodicity, we have evaluated several candidate mechanisms. Lense-Thirring precession of the optically thick outflow envelope, as described by \cite{2019MNRAS.489..282M}, is effectively ruled out on this timescale given the long spin period of ULX-1. We argued that free precession of the neutron star is a more likely mechanism, as the implied ellipticity of order \(10^{-5}\) is consistent with one theoretically supported by a magnetic field of approximately \(7\times10^{14}\ \mathrm{G}\), which is independently motivated by the estimate of the magnetic field a similar value in \cite{Pan2022}. However, the detection of the periodicity is weak, and possibly non-physical. Therefore, in the absence of confirmation of this feature through further observing campaigns of ULX-1, any interpretation of it should be treated as highly tentative.
\\\\
The unusual spectral evolution and other characteristics of NGC 300 ULX-1 found by this work as well as by previous studies make it important for developing our understanding of ULXPs. The questions raised by this work, including about the mechanism behind the source's extreme variability, the possible 60-day periodicity, and the eventual fate of the system, are unlikely to be resolved without further observational data. Continued multi-wavelength, and especially X-ray, monitoring of the source, particularly in the event of another outburst phase, would provide an invaluable opportunity to test these models, discriminate between proposed mechanisms for the variability, and more broadly advance our understanding of the physics of ultraluminous X-ray pulsars, their environments, and super-Eddington accretion.

\section*{Acknowledgements}
 O.H.W. acknowledges financial support from the Haverford College Koshland Integrated Natural Sciences Center (KINSC) Summer Scholars Fund. O.H.W. and S.G. acknowledge the financial support of the Centre national d'études spatiales (CNES). O.H.W. would also like to thank Wynn Ho for feedback on the paper and the undergraduate thesis that formed its basis, and Mason Ng for help with reproducing the methods of \cite{2022ApJ...940..138N}.

\section*{Data Availability Statement}
 The data underlying this article are available in the HEASARC digital archive at \href{https://heasarc.gsfc.nasa.gov/xamin/}{https://heasarc.gsfc.nasa.gov/xamin/}, and can be accessed under OBSIDS 1034200101-97 for the NICER data and 00049834018-68 for the Swift data.
 
\appendix
\section{On the choice of NICER background model \label{3C50 limitations}}
Accurately determining the NICER background in an observation is a difficult endeavor. The NICER X-ray Timing Instrument is a non-imaging detector, making it impossible to obtain a direct empirical measurement of the background in each observation by measuring the count spectrum near the target (in a region without X-ray sources).  Since NICER collects all incoming photons in its 30~arcmin\(^2\) field of view, photons from the target and nearby sources, as well as background events (photons and particles) are undifferentiated.  The different background components originate from the diffuse astrophysical background (cosmic X-ray background, the Local hot bubble, the galactic Halo, and all unresolved X-ray sources), Solar System charged particles\footnote{Particle background is particularly high when the International Space Station passes through the South Atlantic anomaly or over the Terrestrial poles while observing, or during high Solar activity}, cosmic rays, and events from so-called ``optical loading" from sunlight entering the detector.  The astrophysical components depend on the pointing position and may also be time-dependent, if transient or variable sources are in the field of view. The other components, linked with the Solar and Terrestrial environment, are strongly time-variable (on seconds-minutes and days-months timescales) and depend on the orbital position, the Solar angle and the Solar activity. 

The spectrum of the different components can be estimated to build a model of the NICER background to be used for a spectral analysis. Some models rely on a library of background spectra obtained in different environmental conditions (orbit, overshoot/undershoot rates, etc.) from observations of seven source-free fields of the sky (the so-called Rossi X-ray Timing Explorer (RXTE) blank fields). The models \texttt{space-weather}\footnote{See \url{https://heasarc.gsfc.nasa.gov/docs/nicer/analysis_threads/background/}} and \texttt{3C50} \citep{2022AJ....163..130R} exploit these blank fields observations, albeit using different criteria to build the library of background spectra. In contrast, the most recent model \texttt{SCORPEON} is a combination of analytical components (power law, plasma and spectral lines) meant to be fitted simultaneously with the source model. 

The \texttt{SCORPEON} model provides a more robust and reliable approach to account for the NICER background in spectral analyses of X-ray sources for two reasons.  The first one is purely statistical: subtracting a background spectrum from an observed spectrum (background + source) does not preserve the underlying counting statistics, such that the statistically robust approach is to model the background simultaneously with the source.  The second reason is that the blank fields, used at the time of RXTE, only had imaging in the soft X-ray band from the Roentgensatellit (ROSAT). However, the all-sky X-ray survey performed recently by the SRG/eROSITA mission has revealed previously unknown sources in these blank fields. Table~\ref{tab:blankfields} summarizes the properties of the X-ray sources present in the NICER fields of view of these seven blank fields.  To build this table, we searched for X-ray sources within 6\arcmin\ of the pointing of the seven blank fields, in the 5XMM-DR15 catalog\footnote{Available at \url{https://xmm-catalog.irap.omp.eu}} (Webb et al., 2026, in prep.), XMM-Slew3 catalog \citep{2008A&A...480..611S}, Chandra CSC2.0 catalog \citep{2024ApJS..274...22E}, the Neil Gehrels Swift Observatory 2SXPS catalog \citep{2020ApJS..247...54E}, and the eROSITA Data Release 1 (DR1) catalog \citep{2024A&A...682A..34M}. The latter is the most sensitive all-sky X-ray survey, but DR1 only covers the western $\sim50\%$ of the sky.  We note that only RXTE fields \#1, \#2 and \#3 were covered by the eROSITA DR1, for which sources were found within the 6\arcmin\ of the NICER pointing.  No sources from the other catalogs were found in these three RXTE fields -- only one 1eRASS source corresponded to an XMM-SL3 detection (see caption of Table~\ref{tab:blankfields}).  For the other RXTE fields \#4, \#5, \#6 and \#8 (\#7 had been discarded due to the presence of a bright object), no sources were found in the catalogs.

For the eROSITA sources detected, we applied the NICER vignetting function (see Figure~7 in \citealt{2019ApJ...887L..25B}) which reduces the flux with increasing off-axis angle.  For RXTE fields \#1 and \#2, the detected eROSITA sources have a negligible contribution, $F_{\rm X} \leq 10^{-15}\cgsflux$.  However, for field \#3, the sum of the flux contribution from the sources in the field of view is not negligible ($\sim 5\tee{-14}\cgsflux$).  The existence of  X-ray sources in these blank fields will bias the background spectra in the libraries of the \texttt{3C50} model, limiting its effectiveness.  This is particularly true for the spectral analyses of targets with fluxes $\sim \ee{-13}\cgsflux$ (as is the case for NGC~300 ULX-1 in the tail of the decay).  We insist that the absence or presence of sources in the eastern part of the eROSITA sky, at similar or brighter flux levels as in fields \#1, \#2 and \#3, cannot be determined, meaning that the actual bias on the \texttt{3C50} model cannot be quantified.  For these reasons,  the most appropriate NICER background for studying NGC~300 ULX-1, and one which avoids these limitations, is to fit the \texttt{SCORPEON} model together with the target spectrum.

\begin{table*}
\centering
\caption{Fluxes of the X-ray sources present within 6\arcmin\ of the pointing position (columns 2 and 3) of the RXTE blank fields.  The fluxes are given in the 0.2--2.3~keV energy range.  The off-axis angle of the source from the pointing position is used to calculate the scaled flux (in the same energy band), which gives the actual source contribution in a NICER pointing of those RXTE fields. $\dagger$ This source also corresponds to XMM-SL3~J091145.2+145601.}
\begin{tabular}{ccccccc}
\toprule
Blank field & RA  & Dec.  & Name &  Flux & Off-axis & Scaled flux \\
            &  ($\deg$)   &  ($\deg$) &      & ($\cgsflux$) & angle ($\arcmin$) & ($\cgsflux$) \\
\midrule
RXTE 1 &  5.0  & -67.0  & 1eRASS~J002013.3--665513 & 0.33\tee{-13} & 4.96 & 0.01\tee{-13} \\
       &       &        & 1eRASS~J001911.2--670231 & 0.42\tee{-13} & 5.39 & 0.00\tee{-13} \\
RXTE 2 & 60.0  &  +2.0  & 1eRASS~J035941.2+015748  & 0.38\tee{-13} & 5.17 & 0.01\tee{-13} \\
RXTE 3 & 138.0 & +15.0  & 1eRASS~J091148.4+145938  & 0.53\tee{-13} & 2.82 & 0.36\tee{-13} \\
       &       &        & 1eRASS~J091216.8+145952  & 1.22\tee{-13} & 4.06 & 0.12\tee{-13} \\
       &       &        & 1eRASS~J091209.5+145559  & 0.55\tee{-13} & 4.62 & 0.02\tee{-13} \\
       &       &        & 1eRASS~J091141.0+150127  & 0.48\tee{-13} & 4.81 & 0.01\tee{-13} \\
       &       &        & 1eRASS~J091144.9+145557$\dagger$  & 3.05\tee{-13} & 5.45 & 0.03\tee{-13} \\  
       &       &        & 1eRASS~J091137.4+145753  & 0.50\tee{-13} & 5.84 & 0.00\tee{-13} \\
RXTE 4 &  30.0 & +10.0  & -- & -- & -- & -- \\
RXTE 5 & 345.0 & -18.0  & -- & -- & -- & -- \\
RXTE 6 & 160.0 & +72.57 & -- & -- & -- & -- \\
RXTE 8 & 183.7 & +53.3  & -- & -- & -- & -- \\  
\bottomrule
\end{tabular}
\label{tab:blankfields}
\end{table*}

\bibliography{ms}

@PREAMBLE{
 "\providecommand{\noopsort}[1]{}" 
 # "\providecommand{\singleletter}[1]{#1}%" 
}

@ARTICLE{Vasilopoulos2020,
       author = {{Vasilopoulos}, G. and {Lander}, S.~K. and {Koliopanos}, F. and {Bailyn}, C.~D.},
        title = "{M51 ULX-7: superorbital periodicity and constraints on the neutron star magnetic field}",
      journal = {\mnras},
         year = 2020,
        month = feb,
       volume = {491},
       number = {4},
        pages = {4949-4959},
          doi = {10.1093/mnras/stz3298},
archivePrefix = {arXiv},
       eprint = {1911.09670},
 primaryClass = {astro-ph.HE},
       adsurl = {https://ui.adsabs.harvard.edu/abs/2020MNRAS.491.4949V}
}

@ARTICLE{Vasilopoulos2019,
       author = {{Vasilopoulos}, G. and {Petropoulou}, M. and {Koliopanos}, F. and {Ray}, P.~S. and {Bailyn}, C.~D. and {Haberl}, F. and {Gendreau}, K.},
        title = "{NGC 300 ULX1: spin evolution, super-Eddington accretion, and outflows}",
      journal = {\mnras},
         year = 2019,
        month = oct,
       volume = {488},
       number = {4},
        pages = {5225-5231},
          doi = {10.1093/mnras/stz2045},
archivePrefix = {arXiv},
       eprint = {1905.03740},
 primaryClass = {astro-ph.HE},
       adsurl = {https://ui.adsabs.harvard.edu/abs/2019MNRAS.488.5225V}
}

@article{Johnson_McDaniel_2013,
   title={Maximum elastic deformations of relativistic stars},
   volume={88},
   ISSN={1550-2368},
   url={http://dx.doi.org/10.1103/PhysRevD.88.044004},
   DOI={10.1103/physrevd.88.044004},
   number={4},
   journal={Physical Review D},
   publisher={American Physical Society (APS)},
   author={Johnson-McDaniel, Nathan K. and Owen, Benjamin J.},
   year={2013},
   month=aug }

@ARTICLE{Bachetti2014,
       author = {{Bachetti}, M. and {Harrison}, F.~A. and {Walton}, D.~J. and {Grefenstette}, B.~W. and {Chakrabarty}, D. and {F{\"u}rst}, F. and {Barret}, D. and {Beloborodov}, A. and {Boggs}, S.~E. and {Christensen}, F.~E. and {Craig}, W.~W. and {Fabian}, A.~C. and {Hailey}, C.~J. and {Hornschemeier}, A. and {Kaspi}, V. and {Kulkarni}, S.~R. and {Maccarone}, T. and {Miller}, J.~M. and {Rana}, V. and {Stern}, D. and {Tendulkar}, S.~P. and {Tomsick}, J. and {Webb}, N.~A. and {Zhang}, W.~W.},
        title = "{An ultraluminous X-ray source powered by an accreting neutron star}",
      journal = {\nat},
         year = 2014,
        month = oct,
       volume = {514},
       number = {7521},
        pages = {202-204},
          doi = {10.1038/nature13791},
archivePrefix = {arXiv},
       eprint = {1410.3590},
 primaryClass = {astro-ph.HE},
       adsurl = {https://ui.adsabs.harvard.edu/abs/2014Natur.514..202B}
}

@ARTICLE{Pan2022,
       author = {{Pan}, Y.~Y. and {Li}, Z.~S. and {Zhang}, C.~M. and {Zhong}, J.~X.},
        title = "{Study on the magnetic field strength of NGC 300 ULX1}",
      journal = {\mnras},
         year = 2022,
        month = jul,
       volume = {513},
       number = {4},
        pages = {6219-6224},
          doi = {10.1093/mnras/stac1365},
archivePrefix = {arXiv},
       eprint = {2205.09293},
 primaryClass = {astro-ph.HE},
       adsurl = {https://ui.adsabs.harvard.edu/abs/2022MNRAS.513.6219P}
}

@ARTICLE{2019MNRAS.489..282M,
       author = {{Middleton}, M.~J. and {Fragile}, P.~C. and {Ingram}, A. and {Roberts}, T.~P.},
        title = "{The Lense-Thirring timing-accretion plane for ULXs}",
      journal = {\mnras},
         year = 2019,
        month = oct,
       volume = {489},
       number = {1},
        pages = {282-296},
          doi = {10.1093/mnras/stz2005},
archivePrefix = {arXiv},
       eprint = {1905.02731},
 primaryClass = {astro-ph.HE},
       adsurl = {https://ui.adsabs.harvard.edu/abs/2019MNRAS.489..282M}
}

@MISC{2000nsf....9986740L,
       author = {{Lai}, Dong},
        title = "{Magnetically Driven Warping, Precession and Resonances in Accretion Disks}",
 howpublished = {NSF Award Number 9986740. Directorate for Mathematical and Physical Sciences, Division Of Astronomical Sciences. 2000.},
         year = 2000,
        month = jul,
        pages = {86740},
       adsurl = {https://ui.adsabs.harvard.edu/abs/2000nsf....9986740L}
}

@ARTICLE{1996MNRAS.281..357P,
       author = {{Pringle}, J.~E.},
        title = "{Self-induced warping of accretion discs}",
      journal = {\mnras},
         year = 1996,
        month = jul,
       volume = {281},
       number = {1},
        pages = {357-361},
          doi = {10.1093/mnras/281.1.357},
       adsurl = {https://ui.adsabs.harvard.edu/abs/1996MNRAS.281..357P}
}

@ARTICLE{3C50,
       author = {{Remillard}, Ronald A. and {Loewenstein}, Michael and {Steiner}, James F. and {Prigozhin}, Gregory Y. and {LaMarr}, Beverly and {Enoto}, Teruaki and {Gendreau}, Keith C. and {Arzoumanian}, Zaven and {Markwardt}, Craig and {Basak}, Arkadip and {Stevens}, Abigail L. and {Ray}, Paul S. and {Altamirano}, Diego and {Buisson}, Douglas J.~K.},
        title = "{An Empirical Background Model for the NICER X-Ray Timing Instrument}",
      journal = {\aj},
         year = 2022,
        month = mar,
       volume = {163},
       number = {3},
          eid = {130},
        pages = {130},
          doi = {10.3847/1538-3881/ac4ae6},
archivePrefix = {arXiv},
       eprint = {2105.09901},
 primaryClass = {astro-ph.IM},
       adsurl = {https://ui.adsabs.harvard.edu/abs/2022AJ....163..130R}
}

@ARTICLE{2018MNRAS.476L..45C,
       author = {{Carpano}, S. and {Haberl}, F. and {Maitra}, C. and {Vasilopoulos}, G.},
        title = "{Discovery of pulsations from NGC 300 ULX1 and its fast period evolution}",
      journal = {\mnras},
         year = 2018,
        month = may,
       volume = {476},
       number = {1},
        pages = {L45-L49},
          doi = {10.1093/mnrasl/sly030},
archivePrefix = {arXiv},
       eprint = {1802.10341},
 primaryClass = {astro-ph.HE},
       adsurl = {https://ui.adsabs.harvard.edu/abs/2018MNRAS.476L..45C}
}

@ARTICLE{2019ApJ...879..130R,
       author = {{Ray}, Paul S. and others},
        title = "{Anti-glitches in the Ultraluminous Accreting Pulsar NGC 300 ULX-1 Observed with NICER}",
      journal = {\apj},
         year = 2019,
        month = jul,
       volume = {879},
       number = {2},
          eid = {130},
        pages = {130},
          doi = {10.3847/1538-4357/ab24d8},
archivePrefix = {arXiv},
       eprint = {1811.09218},
 primaryClass = {astro-ph.HE},
       adsurl = {https://ui.adsabs.harvard.edu/abs/2019ApJ...879..130R}
}

@ARTICLE{2019MNRAS.488.5225V,
       author = {{Vasilopoulos}, G. and {Petropoulou}, M. and {Koliopanos}, F. and {Ray}, P.~S. and {Bailyn}, C.~B. and {Haberl}, F. and {Gendreau}, K.},
        title = "{NGC 300 ULX1: spin evolution, super-Eddington accretion, and outflows}",
      journal = {\mnras},
         year = 2019,
        month = oct,
       volume = {488},
       number = {4},
        pages = {5225-5231},
          doi = {10.1093/mnras/stz2045},
archivePrefix = {arXiv},
       eprint = {1905.03740},
 primaryClass = {astro-ph.HE},
       adsurl = {https://ui.adsabs.harvard.edu/abs/2019MNRAS.488.5225V}
}

@ARTICLE{2022AJ....163..130R,
       author = {{Remillard}, Ronald A. and others},
        title = "{An Empirical Background Model for the NICER X-Ray Timing Instrument}",
      journal = {\aj},
         year = 2022,
        month = mar,
       volume = {163},
       number = {3},
          eid = {130},
        pages = {130},
          doi = {10.3847/1538-3881/ac4ae6},
archivePrefix = {arXiv},
       eprint = {2105.09901},
 primaryClass = {astro-ph.IM},
       adsurl = {https://ui.adsabs.harvard.edu/abs/2022AJ....163..130R}
}

@ARTICLE{2010CBET.2289....1M,
       author = {{Monard}, L.~A.~G.},
        title = "{Supernova 2010da in NGC 300}",
      journal = {Central Bureau Electronic Telegrams},
         year = 2010,
        month = may,
       volume = {2289},
        pages = {1},
       adsurl = {https://ui.adsabs.harvard.edu/abs/2010CBET.2289....1M}
}

@ARTICLE{2011ApJ...739L..51B,
       author = {{Binder}, B. and others},
        title = "{Chandra Detection of SN 2010da Four Months After Outburst: Evidence for a High-mass X-Ray Binary in NGC 300}",
      journal = {\apjl},
         year = 2011,
        month = oct,
       volume = {739},
       number = {2},
          eid = {L51},
        pages = {L51},
          doi = {10.1088/2041-8205/739/2/L51},
archivePrefix = {arXiv},
       eprint = {1105.2317},
 primaryClass = {astro-ph.HE},
       adsurl = {https://ui.adsabs.harvard.edu/abs/2011ApJ...739L..51B}
}

@ARTICLE{2016MNRAS.457.1636B,
       author = {{Binder}, B. and others},
        title = "{Recurring X-ray outbursts in the supernova impostor SN 2010da in NGC 300}",
      journal = {\mnras},
         year = 2016,
        month = apr,
       volume = {457},
       number = {2},
        pages = {1636-1643},
          doi = {10.1093/mnras/stw119},
archivePrefix = {arXiv},
       eprint = {1601.02542},
 primaryClass = {astro-ph.HE},
       adsurl = {https://ui.adsabs.harvard.edu/abs/2016MNRAS.457.1636B}
}

@ARTICLE{2022ApJ...940..138N,
       author = {{Ng}, Mason and {Remillard}, Ronald A. and {Steiner}, James F. and {Chakrabarty}, Deepto and {Pasham}, Dheeraj R.},
        title = "{Spectral Evolution of Ultraluminous X-Ray Pulsar NGC 300 ULX-1}",
      journal = {\apj},
         year = 2022,
        month = dec,
       volume = {940},
       number = {2},
          eid = {138},
        pages = {138},
          doi = {10.3847/1538-4357/ac9965},
archivePrefix = {arXiv},
       eprint = {2210.05678},
 primaryClass = {astro-ph.HE},
       adsurl = {https://ui.adsabs.harvard.edu/abs/2022ApJ...940..138N}
}

@ARTICLE{2024A&A...682A..34M,
       author = {{Merloni}, A. and others},
        title = "{The SRG/eROSITA all-sky survey. First X-ray catalogues and data release of the western Galactic hemisphere}",
      journal = {\aap},
         year = 2024,
        month = feb,
       volume = {682},
          eid = {A34},
        pages = {A34},
          doi = {10.1051/0004-6361/202347165},
archivePrefix = {arXiv},
       eprint = {2401.17274},
 primaryClass = {astro-ph.HE},
       adsurl = {https://ui.adsabs.harvard.edu/abs/2024A&A...682A..34M}
}

@INPROCEEDINGS{1996ASPC..101...17A,
       author = {{Arnaud}, K.~A.},
        title = "{XSPEC: The First Ten Years}",
    booktitle = {Astronomical Data Analysis Software and Systems V},
         year = 1996,
       editor = {{Jacoby}, George H. and {Barnes}, Jeannette},
       series = {Astronomical Society of the Pacific Conference Series},
       volume = {101},
        month = jan,
        pages = {17},
       adsurl = {https://ui.adsabs.harvard.edu/abs/1996ASPC..101...17A}
}

@ARTICLE{2019A&A...626A..18C,
       author = {{Chashkina}, Anna and {Lipunova}, Galina and {Abolmasov}, Pavel and {Poutanen}, Juri},
        title = "{Super-Eddington accretion discs with advection and outflows around magnetized neutron stars}",
      journal = {\aap},
         year = 2019,
        month = jun,
       volume = {626},
          eid = {A18},
        pages = {A18},
          doi = {10.1051/0004-6361/201834414},
archivePrefix = {arXiv},
       eprint = {1902.04609},
 primaryClass = {astro-ph.HE},
       adsurl = {https://ui.adsabs.harvard.edu/abs/2019A&A...626A..18C}
}

@article{PhysRevD.101.103009,
  title = {Gravitational waves from transient neutron star $f$-mode oscillations},
  author = {Ho, Wynn C. G. and Jones, D. I. and Andersson, Nils and Espinoza, Crist\'obal M.},
  journal = {Phys. Rev. D},
  volume = {101},
  issue = {10},
  pages = {103009},
  numpages = {6},
  year = {2020},
  month = {May},
  publisher = {American Physical Society},
  doi = {10.1103/PhysRevD.101.103009},
  url = {https://link.aps.org/doi/10.1103/PhysRevD.101.103009}
}

@ARTICLE{2025ApJ...983...53C,
       author = {{Chen{\'e}}, Andr{\'e}-Nicolas and {Vasilopoulos}, Georgios and {Oskinova}, Lidia M. and {Mart{\'\i}nez-V{\'a}zquez}, Clara},
        title = "{Detection of the Optical Counterpart of the Transient ULX NGC 300 ULX-1: A Nascent Black Hole-neutron Star Binary?}",
      journal = {\apj},
         year = 2025,
        month = apr,
       volume = {983},
       number = {1},
          eid = {53},
        pages = {53},
          doi = {10.3847/1538-4357/adbe78},
archivePrefix = {arXiv},
       eprint = {2503.02120},
 primaryClass = {astro-ph.SR},
       adsurl = {https://ui.adsabs.harvard.edu/abs/2025ApJ...983...53C}
}

@ARTICLE{2026arXiv260413711B,
       author = {{Beasor}, Emma R. and {Lau}, Ryan and {Smith}, Nathan and {Walton}, Dominic J. and {Heida}, Marianne and {Davies}, Ben},
        title = "{JWST spectroscopy of SN 2010da/NGC 300 ULX-1: a surviving star hidden by dust}",
      journal = {arXiv e-prints},
         year = 2026,
        month = apr,
          eid = {arXiv:2604.13711},
        pages = {arXiv:2604.13711},
          doi = {10.48550/arXiv.2604.13711},
archivePrefix = {arXiv},
       eprint = {2604.13711},
 primaryClass = {astro-ph.HE},
       adsurl = {https://ui.adsabs.harvard.edu/abs/2026arXiv260413711B}
}

@ARTICLE{2011MNRAS.414.1679E,
       author = {{Espinoza}, C.~M. and {Lyne}, A.~G. and {Stappers}, B.~W. and {Kramer}, M.},
        title = "{A study of 315 glitches in the rotation of 102 pulsars}",
      journal = {\mnras},
         year = 2011,
        month = jun,
       volume = {414},
       number = {2},
        pages = {1679-1704},
          doi = {10.1111/j.1365-2966.2011.18503.x},
archivePrefix = {arXiv},
       eprint = {1102.1743},
 primaryClass = {astro-ph.HE},
       adsurl = {https://ui.adsabs.harvard.edu/abs/2011MNRAS.414.1679E}
}

@ARTICLE{2021ApJ...910...74B,
       author = {{Binder}, Breanna A. and {Sy}, Janelle M. and {Eracleous}, Michael and {Christodoulou}, Dimitris M. and {Bhattacharya}, Sayantan and {Cappallo}, Rigel and {Laycock}, Silas and {Plucinsky}, Paul P. and {Williams}, Benjamin F.},
        title = "{The Wolf-Rayet + Black Hole Binary NGC 300 X-1: What is the Mass of the Black Hole?}",
      journal = {\apj},
         year = 2021,
        month = mar,
       volume = {910},
       number = {1},
          eid = {74},
        pages = {74},
          doi = {10.3847/1538-4357/abe6a9},
archivePrefix = {arXiv},
       eprint = {2102.07065},
 primaryClass = {astro-ph.HE},
       adsurl = {https://ui.adsabs.harvard.edu/abs/2021ApJ...910...74B}
}

@ARTICLE{2023NewAR..9601672K,
       author = {{King}, Andrew and {Lasota}, Jean-Pierre and {Middleton}, Matthew},
        title = "{Ultraluminous X-ray sources}",
      journal = {New Astron. Reviews},
         year = 2023,
        month = jun,
       volume = {96},
          eid = {101672},
        pages = {101672},
          doi = {10.1016/j.newar.2022.101672},
archivePrefix = {arXiv},
       eprint = {2302.10605},
 primaryClass = {astro-ph.HE},
       adsurl = {https://ui.adsabs.harvard.edu/abs/2023NewAR..9601672K}
}

@ARTICLE{2015MNRAS.454.2539M,
       author = {{Mushtukov}, Alexander A. and {Suleimanov}, Valery F. and {Tsygankov}, Sergey S. and {Poutanen}, Juri},
        title = "{On the maximum accretion luminosity of magnetized neutron stars: connecting X-ray pulsars and ultraluminous X-ray sources}",
      journal = {\mnras},
         year = 2015,
        month = dec,
       volume = {454},
       number = {3},
        pages = {2539-2548},
          doi = {10.1093/mnras/stv2087},
archivePrefix = {arXiv},
       eprint = {1506.03600},
 primaryClass = {astro-ph.HE},
       adsurl = {https://ui.adsabs.harvard.edu/abs/2015MNRAS.454.2539M}
}

@ARTICLE{1979ApJ...228..939C,
       author = {{Cash}, W.},
        title = "{Parameter estimation in astronomy through application of the likelihood ratio.}",
      journal = {\apj},
         year = 1979,
        month = mar,
       volume = {228},
        pages = {939-947},
          doi = {10.1086/156922},
       adsurl = {https://ui.adsabs.harvard.edu/abs/1979ApJ...228..939C}
}

@ARTICLE{2025ApJ...983...99A,
       author = {{Abac}, A.~G. and {Abbott}, R. and {Abouelfettouh}, I. and {Acernese}, F. and {Ackley}, K. and {Adhicary}, S. and {Adhikari}, N. and {Adhikari}, R.~X. and {Adkins}, V.~K. and {Agarwal}, D. and {Agathos}, M. and {Aghaei Abchouyeh}, M. and {Aguiar}, O.~D. and {Aguilar}, I. and {Aiello}, L. and {Ain}, A. and {Ajith}, P. and {Akutsu}, T. and {Albanesi}, S. and {Alfaidi}, R.~A. and {Al-Jodah}, A. and {All{\'e}n{\'e}}, C. and {Allocca}, A. and {Al-Shammari}, S. and {Altin}, P.~A. and {Alvarez-Lopez}, S. and {Amato}, A. and {Amez-Droz}, L. and {Amorosi}, A. and {Amra}, C. and {Ananyeva}, A. and {Anderson}, S.~B. and {Anderson}, W.~G. and {Andia}, M. and {Ando}, M. and {Andrade}, T. and {Andres}, N. and {Andr{\'e}s-Carcasona}, M. and {Andri{\'c}}, T. and {Anglin}, J. and {Ansoldi}, S. and {Antelis}, J.~M. and {Antier}, S. and {Aoumi}, M. and {Appavuravther}, E.~Z. and {Appert}, S. and {Apple}, S.~K. and {Arai}, K. and {Araya}, A. and {Araya}, M.~C. and {Areeda}, J.~S. and {Argianas}, L. and {Aritomi}, N. and {Armato}, F. and {Arnaud}, N. and {Arogeti}, M. and {Aronson}, S.~M. and {Ashton}, G. and {Aso}, Y. and {Assiduo}, M. and {Assis de Souza Melo}, S. and {Aston}, S.~M. and {Astone}, P. and {Attadio}, F. and {Aubin}, F. and {AultONeal}, K. and {Avallone}, G. and {Babak}, S. and {Badaracco}, F. and {Badger}, C. and {Bae}, S. and {Bagnasco}, S. and {Bagui}, E. and {Baier}, J.~G. and {Baiotti}, L. and {Bajpai}, R. and {Baka}, T. and {Ball}, M. and {Ballardin}, G. and {Ballmer}, S.~W. and {Banagiri}, S. and {Banerjee}, B. and {Bankar}, D. and {Baral}, P. and {Barayoga}, J.~C. and {Barish}, B.~C. and {Barker}, D. and {Barneo}, P. and {Barone}, F. and {Barr}, B. and {Barsotti}, L. and {Barsuglia}, M. and {Barta}, D. and {Bartoletti}, A.~M. and {Barton}, M.~A. and {Bartos}, I. and {Basak}, S. and {Basalaev}, A. and {Bassiri}, R. and {Basti}, A. and {Bates}, D.~E. and {Bawaj}, M. and {Baxi}, P. and {Bayley}, J.~C. and {Baylor}, A.~C. and {Baynard}, II, P.~A. and {Bazzan}, M. and {Bedakihale}, V.~M. and {Beirnaert}, F. and {Bejger}, M. and {Belardinelli}, D. and {Bell}, A.~S. and {Benedetto}, V. and {Benoit}, W. and {Bentley}, J.~D. and {Ben Yaala}, M. and {Bera}, S. and {Berbel}, M. and {Bergamin}, F. and {Berger}, B.~K. and {Bernuzzi}, S. and {Beroiz}, M. and {Bersanetti}, D. and {Bertolini}, A. and {Betzwieser}, J. and {Beveridge}, D. and {Bevins}, N. and {Bhandare}, R. and {Bhardwaj}, U. and {Bhatt}, R. and {Bhattacharjee}, D. and {Bhaumik}, S. and {Bhowmick}, S. and {Bianchi}, A. and {Bilenko}, I.~A. and {Billingsley}, G. and {Binetti}, A. and {Bini}, S. and {Birnholtz}, O. and {Biscoveanu}, S. and {Bisht}, A. and {Bitossi}, M. and {Bizouard}, M.-A. and {Blackburn}, J.~K. and {Blagg}, L.~A. and {Blair}, C.~D. and {Blair}, D.~G. and {Bobba}, F. and {Bode}, N. and {Boileau}, G. and {Boldrini}, M. and {Bolingbroke}, G.~N. and {Bolliand}, A. and {Bonavena}, L.~D. and {Bondarescu}, R. and {Bondu}, F. and {Bonilla}, E. and {Bonilla}, M.~S. and {Bonino}, A. and {Bonnand}, R. and {Booker}, P. and {Borchers}, A. and {Boschi}, V. and {Bose}, S. and {Bossilkov}, V. and {Boudart}, V. and {Boudon}, A. and {Bozzi}, A. and {Bradaschia}, C. and {Brady}, P.~R. and {Braglia}, M. and {Branch}, A. and {Branchesi}, M. and {Brandt}, J. and {Braun}, I. and {Breschi}, M. and {Briant}, T. and {Brillet}, A. and {Brinkmann}, M. and {Brockill}, P. and {Brockmueller}, E. and {Brooks}, A.~F. and {Brown}, B.~C. and {Brown}, D.~D. and {Brozzetti}, M.~L. and {Brunett}, S. and {Bruno}, G. and {Bruntz}, R. and {Bryant}, J. and {Bucci}, F. and {Buchanan}, J. and {Bulashenko}, O. and {Bulik}, T. and {Bulten}, H.~J. and {Buonanno}, A. and {Burtnyk}, K. and {Buscicchio}, R. and {Buskulic}, D. and {Buy}, C. and {Byer}, R.~L.},
        title = "{Search for Continuous Gravitational Waves from Known Pulsars in the First Part of the Fourth LIGO-Virgo-KAGRA Observing Run}",
      journal = {\apj},
         year = 2025,
        month = apr,
       volume = {983},
       number = {2},
          eid = {99},
        pages = {99},
          doi = {10.3847/1538-4357/adb3a0},
archivePrefix = {arXiv},
       eprint = {2501.01495},
 primaryClass = {astro-ph.HE},
       adsurl = {https://ui.adsabs.harvard.edu/abs/2025ApJ...983...99A}
}

@ARTICLE{2008A&A...480..611S,
       author = {{Saxton}, R.~D. and {Read}, A.~M. and {Esquej}, P. and {Freyberg}, M.~J. and {Altieri}, B. and {Bermejo}, D.},
        title = "{The first XMM-Newton slew survey catalogue: XMMSL1}",
      journal = {\aap},
         year = 2008,
        month = mar,
       volume = {480},
       number = {2},
        pages = {611-622},
          doi = {10.1051/0004-6361:20079193},
archivePrefix = {arXiv},
       eprint = {0801.3732},
 primaryClass = {astro-ph},
       adsurl = {https://ui.adsabs.harvard.edu/abs/2008A&A...480..611S}
}

@ARTICLE{2024ApJS..274...22E,
       author = {{Evans}, Ian N. and {Evans}, Janet D. and {Mart{\'\i}nez-Galarza}, J. Rafael and {Miller}, Joseph B. and {Primini}, Francis A. and {Azadi}, Mojegan and {Burke}, Douglas J. and {Civano}, Francesca M. and {D'Abrusco}, Raffaele and {Fabbiano}, Giuseppina and {Graessle}, Dale E. and {Grier}, John D. and {Houck}, John C. and {Lauer}, Jennifer and {McCollough}, Michael L. and {Nowak}, Michael A. and {Plummer}, David A. and {Rots}, Arnold H. and {Siemiginowska}, Aneta and {Tibbetts}, Michael S.},
        title = "{The Chandra Source Catalog Release 2 Series}",
      journal = {\apjs},
         year = 2024,
        month = oct,
       volume = {274},
       number = {2},
          eid = {22},
        pages = {22},
          doi = {10.3847/1538-4365/ad6319},
archivePrefix = {arXiv},
       eprint = {2407.10799},
 primaryClass = {astro-ph.HE},
       adsurl = {https://ui.adsabs.harvard.edu/abs/2024ApJS..274...22E}
}

@ARTICLE{2020ApJS..247...54E,
       author = {{Evans}, P.~A. and {Page}, K.~L. and {Osborne}, J.~P. and {Beardmore}, A.~P. and {Willingale}, R. and {Burrows}, D.~N. and {Kennea}, J.~A. and {Perri}, M. and {Capalbi}, M. and {Tagliaferri}, G. and {Cenko}, S.~B.},
        title = "{2SXPS: An Improved and Expanded Swift X-Ray Telescope Point-source Catalog}",
      journal = {\apjs},
         year = 2020,
        month = apr,
       volume = {247},
       number = {2},
          eid = {54},
        pages = {54},
          doi = {10.3847/1538-4365/ab7db9},
archivePrefix = {arXiv},
       eprint = {1911.11710},
 primaryClass = {astro-ph.IM},
       adsurl = {https://ui.adsabs.harvard.edu/abs/2020ApJS..247...54E}
}

@ARTICLE{2019ApJ...887L..25B,
       author = {{Bogdanov}, Slavko and {Guillot}, Sebastien and {Ray}, Paul S. and {Wolff}, Michael T. and {Chakrabarty}, Deepto and {Ho}, Wynn C.~G. and {Kerr}, Matthew and {Lamb}, Frederick K. and {Lommen}, Andrea and {Ludlam}, Renee M. and {Milburn}, Reilly and {Montano}, Sergio and {Miller}, M. Coleman and {Baub{\"o}ck}, Michi and {{\"O}zel}, Feryal and {Psaltis}, Dimitrios and {Remillard}, Ronald A. and {Riley}, Thomas E. and {Steiner}, James F. and {Strohmayer}, Tod E. and {Watts}, Anna L. and {Wood}, Kent S. and {Zeldes}, Jesse and {Enoto}, Teruaki and {Okajima}, Takashi and {Kellogg}, James W. and {Baker}, Charles and {Markwardt}, Craig B. and {Arzoumanian}, Zaven and {Gendreau}, Keith C.},
        title = "{Constraining the Neutron Star Mass-Radius Relation and Dense Matter Equation of State with NICER. I. The Millisecond Pulsar X-Ray Data Set}",
      journal = {\apjl},
         year = 2019,
        month = dec,
       volume = {887},
       number = {1},
          eid = {L25},
        pages = {L25},
          doi = {10.3847/2041-8213/ab53eb},
archivePrefix = {arXiv},
       eprint = {1912.05706},
 primaryClass = {astro-ph.HE},
       adsurl = {https://ui.adsabs.harvard.edu/abs/2019ApJ...887L..25B}
}

@ARTICLE{2008MNRAS.385..531H,
       author = {{Haskell}, B. and {Samuelsson}, L. and {Glampedakis}, K. and {Andersson}, N.},
        title = "{Modelling magnetically deformed neutron stars}",
      journal = {\mnras},
         year = 2008,
        month = mar,
       volume = {385},
       number = {1},
        pages = {531-542},
          doi = {10.1111/j.1365-2966.2008.12861.x},
archivePrefix = {arXiv},
       eprint = {0705.1780},
 primaryClass = {astro-ph},
       adsurl = {https://ui.adsabs.harvard.edu/abs/2008MNRAS.385..531H}
}
\bibliographystyle{mnras}


\bsp	
\label{lastpage}
\end{document}